\documentclass[10pt,a4paper]{article}
\usepackage[utf8]{inputenc}
\usepackage[T1]{fontenc}
\usepackage[a4paper,top=25mm,bottom=28mm,left=23mm,right=23mm]{geometry}
\usepackage[section]{placeins}
\usepackage{amsmath}
\usepackage{amssymb}
\usepackage{amsfonts}
\usepackage{bm}
\usepackage{graphicx}
\usepackage{xcolor}
\usepackage{booktabs}
\usepackage{tabularx}
\usepackage{hyperref}

\hypersetup{
  colorlinks=true,
  linkcolor=blue!60!black,
  citecolor=blue!60!black,
  urlcolor=blue!60!black
}

\begin{document}

\title{Critical values in multi-opinion dynamics}
\author{Taksu Cheon\\
 \small
 Laboratory of Physics, Kochi University of Technology, Tosa Yamada, Kochi 782-8502, Japan}

\date{\today}

\maketitle

\begin{abstract}
We generalize Galam's majority-rule opinion dynamics model ($r = 3$) to an arbitrary number of opinions $m$ and inflexible shares $(a_1, \dots, a_m)$ as a closed-form discrete-time map. All fixed points reduce to a single-variable algebraic equation, and an explicit Jacobian characteristic equation yields the unified threshold formula $a_{\mathrm{cr}}(k, s) = (\sqrt{s + k} + \sqrt{s})^{-2}$ for $k$ symmetric inflexible factions competing against $s$ floating factions. Organizing the $m = 3, 4$ dynamics by $k$ reveals mechanisms absent from the binary model: minority breakthroughs via opposition splits at $k = 1$ (\textit{tertius gaudens} at $10.1\%$ for $m = 3$; unintended \textit{divide et impera} at $7.2\%$ for $m = 4$); implicit exclusion at $k = 2$ (strong and weak Duverger thresholds at $13.4\%$ and $8.6\%$) and $k = 3$ (the exact rational $1/9$ ``one-third wall''); and tie-driven first-order ``deadlock hysteresis'' for $k \ge 3$, forming a five-attractor window bounded by a ``dominance cliff'' at $m = 4, k = 4$. Both implicit exclusion and deadlock hysteresis survive asymmetric perturbations. As $m \to \infty$, the hysteresis window in total inflexible share widens to $(1/2, 1)$, while the single-inflexible breakthrough scales as $1/(4m)$ and the cartel cost approaches $1 - 2/\sqrt{k}$.
\end{abstract}

\section{Introduction}
\label{sec1}

The Galam model~\cite{galam1986,galam2012,galam2020}, which describes how repeated majority-rule updates in small discussion groups drive collective opinion convergence, is a standard framework in statistical-physics studies of opinion dynamics~\cite{castellano2009,chen2005}. Through the interaction between conformist floaters and unwavering inflexibles, it has revealed critical phenomena of minority dominance. In the two-opinion model ($m = 2$) with group size $r = 3$, once the inflexible share $a$ of a single faction exceeds the ``democratic dictatorship'' threshold $a_{\mathrm{dict}} = 3 - 2\sqrt{2} \approx 17.16\%$, the stable fixed point favoring the opposition disappears via a saddle-node bifurcation, and the inflexible faction reaches unanimity from any initial condition~\cite{galam2007}. Similar critical transitions driven by zealots, committed minorities, or independent voters have been studied across the voter model, information-cascade voting models, the naming game, and the nonlinear $q$-voter model~\cite{mobilia2007,hisakado2010,xie2011,martins2013,verma2014,mobilia2015}. Experimental studies of tipping points in social conventions~\cite{centola2018} and recent work on group and higher-order interactions~\cite{noonan2021,iacopini2022,galam2022} have clarified how local group structure shapes minority-driven transition points. In multistate $q$-voter models, increasing the number of opinion states beyond two can turn a continuous transition into a discontinuous one~\cite{nowak2021,nowak2022}.

When extended from two choices to three, four, and general $m$ opinions (see Ref.~\cite{gekle2005} for the three-opinion model without inflexibles), the Galam model exhibits qualitative mechanisms absent from the binary case, beyond a simple reduction in critical values. Organizing the dynamics by the number $k$ of factions holding inflexible cores ($k = 1, \dots, m$) reveals a clear structure across $m$. With a single inflexible faction ($k = 1$), splitting the opposition from two camps ($m = 3$, $10.10\%$) to three ($m = 4$, $7.18\%$) stabilizes minority breakthroughs in the $10\text{--}12\%$ band that finite-population fluctuations wash out at $m = 3$. When two factions hold inflexibles ($k = 2$), an implicit entry barrier forms without institutional rules, eliminating a unified floating challenger at $13.40\%$ and two split challengers at $8.58\%$ within a nested two-parameter bifurcation diagram. At $k = 3$, three established camps create an exact rational $1/9$ barrier against a fourth floating opinion ($m = 4$). For $k \ge 3$, friction from three-way ties turns the continuous deadlock transition of the binary model into first-order deadlock hysteresis that becomes structurally stable at $m = 4, k = 4$.

In Sec.~\ref{sec2}, we derive the exact closed-form $r = 3$ Galam map for arbitrary $m$ and arbitrary inflexible allocations $(a_1, \dots, a_m)$, reduce all fixed points to a single-variable algebraic equation, and obtain the closed-form Jacobian stability spectrum and unified critical-value formulas for general $(m, k)$. Section~\ref{sec3} analyzes single-inflexible dynamics ($k = 1$) across $m = 2, 3, 4$, contrasting the narrow deterministic basin of the \textit{tertius gaudens} threshold at $m = 3$ with finite-$N$ stabilization under unintended \textit{divide et impera} at $m = 4$. Section~\ref{sec4} covers two-inflexible dynamics ($k = 2$), unifying the strong and weak Duverger thresholds in the nested $(a, b)$ phase diagram. Section~\ref{sec5} turns to three-inflexible dynamics ($k = 3$), addressing the one-third wall and the $(a, a, c, 0)$ cartel boundary at $m = 4$ alongside the onset of deadlock hysteresis at $m = 3$ (and on the $D = 0$ boundary). Section~\ref{sec6} analyzes four-inflexible dynamics ($k = 4$), including the five-attractor hysteresis window, the dominance cliff, the effective potential, finite-$N$ persistence, and the $3 + 1$ and $2 + 2$ symmetry-breaking phase diagrams. Section~\ref{sec7} summarizes the multi-opinion picture and discusses its political-science implications. Appendix~\ref{appa} gives a physical classification of the critical values and organizes the general-$m$ attractor menus, including the threshold reversal at $m = 9 \to 10$.

\section{Closed-form map and fixed-point structure for general \texorpdfstring{$m$}{m} opinions}
\label{sec2}

Consider an infinite well-mixed population ($N \to \infty$) with $m$ opinion states $i \in \{1, \dots, m\}$. At discrete time step $n$, let $p_{i,n}$ denote the total share of opinion $i$ ($\sum_{i=1}^m p_{i,n} = 1$), $a_i$ the share of inflexibles holding opinion $i$ ($p_{i,n} \ge a_i \ge 0$), and $A_{\mathrm{tot}} = \sum_{j=1}^m a_j \le 1$ the total inflexible share. At each step, agents are randomly grouped into triads ($r = 3$). If at least two members of a triad share the same opinion $j$, all floaters in the group adopt opinion $j$; if all three members hold distinct opinions (a three-way tie), everyone retains their current opinion. Inflexibles never change their opinion.

Instead of enumerating all group configurations, we compute the probability that an arbitrary focal agent holds opinion $i$ at the next step. With probability $a_i$, the focal agent is an opinion-$i$ inflexible and always retains opinion $i$. With probability $p_i - a_i$, the focal agent is an opinion-$i$ floater and loses opinion $i$ only when the other two group members share some other opinion $\ell \neq i$, which occurs with probability $\sum_{\ell \neq i} p_\ell^2$. With probability $\sum_{j \neq i}(p_j - a_j) = 1 - p_i - (A_{\mathrm{tot}} - a_i)$, the focal agent is a floater of opinion $j \neq i$ and switches to opinion $i$ only when the other two members both hold opinion $i$ (probability $p_i^2$). Summing these contributions and introducing the sum of squares $S_2 = \sum_{j=1}^m p_j^2$, the cubic terms $p_i^3$ cancel identically, yielding the compact exact evolution map for arbitrary $m$ and $(a_1, \dots, a_m)$:
\begin{equation}
\label{eq1}
p_{i,n+1} - p_{i,n} = (1 - A_{\mathrm{tot}})p_{i,n}^2 - (p_{i,n} - a_i)S_2, \qquad i = 1, \dots, m .
\end{equation}
Summing over all components gives $\sum_{i=1}^m (p_{i,n+1} - p_{i,n}) = (1 - A_{\mathrm{tot}})S_2 - (1 - A_{\mathrm{tot}})S_2 = 0$, so normalization is preserved automatically. Setting $m = 2$ with $p_1 = p$, $p_2 = 1 - p$, $a_1 = a$, and $a_2 = 0$ reproduces Galam's two-opinion map $p_{n+1} = 3p_n^2 - 2p_n^3 + (1 - p_n)^2 a$.

To find the fixed points $p_{i,n+1} = p_{i,n} = p_i$ of Eq.~\eqref{eq1} for $A_{\mathrm{tot}} < 1$ (for $A_{\mathrm{tot}} = 1$, the system is trivially frozen at $p_i = a_i$), we introduce the auxiliary variable
\begin{equation}
\label{eq2}
x \equiv \frac{S_2}{1 - A_{\mathrm{tot}}} .
\end{equation}
Each component then satisfies an independent quadratic equation $p_i^2 - x p_i + a_i x = 0$, coupled to the others only through $x$. Fixed-point components therefore fall into two classes. Any pure-floater faction ($a_i = 0$) satisfies $p_i(p_i - x) = 0$, so it is either extinct ($p_i = 0$) or shares the common surviving value $p_i = x$. Any faction with inflexibles ($a_i > 0$) takes one of two branches:
\begin{equation}
\label{eq3}
p_i = p_{\pm}(x; a_i) \equiv \frac{x \pm \sqrt{x(x - 4a_i)}}{2} .
\end{equation}
Since $p_i^2 = x p_i - a_i x$ holds for every $i$, any solution obeying the normalization constraint $\sum_{i=1}^m p_i = 1$ automatically satisfies $\sum_{i=1}^m p_i^2 = x(1 - A_{\mathrm{tot}}) = S_2$, fulfilling the self-consistency condition~\eqref{eq2} identically.

Consider now the symmetric case in which $k$ factions each hold an equal inflexible share $a$ while the remaining $m - k$ factions consist solely of floaters. Suppose that at a fixed point, $s$ pure-floater factions survive at $p_i = x$, while $k_+$ inflexible factions occupy the $p_+$ branch and $k_-$ occupy the $p_-$ branch ($k_+ + k_- = k$, $d = k_+ - k_-$). The normalization condition $\sum p_i = 1$ becomes
\begin{equation}
\label{eq4}
\left(s + \frac{k}{2}\right)x + \frac{d}{2}\sqrt{x(x - 4a)} = 1 .
\end{equation}
If $d = 0$, then $x = 1/(s + k/2)$ with existence condition $a \le 1/(4s + 2k)$. If $d \neq 0$, squaring both sides yields the quadratic equation in $x$,
\begin{equation}
\label{eq5}
(s^2 + sk + k_+ k_-)x^2 - (2s + k - d^2 a)x + 1 = 0 .
\end{equation}
Setting the discriminant of Eq.~\eqref{eq5} to zero immediately gives closed-form saddle-node bifurcation thresholds for general $(m, k)$. In particular, for $(s, k_+, k_-) = (s, 0, k)$ ($d = -k$), the vanishing discriminant $(2s + k - k^2 a)^2 = 4s(s + k)$ with positive root $x^\star = [s(s + k)]^{-1/2}$ yields the single master formula
\begin{equation}
\label{eq5cr}
a_{\mathrm{cr}}(k, s) = \bigl(\sqrt{s + k} + \sqrt{s}\bigr)^{-2} ,
\end{equation}
which governs $k$ symmetric inflexible factions competing against $s$ balanced floating factions. For the full-symmetry dominance-collapse branch $(s, k_+, k_-) = (0, 1, m - 1)$ with $m \ge 3$, Eq.~\eqref{eq5} has the same algebraic form and yields $a_{\mathrm{cr}}(m - 2, 1) = (\sqrt{m - 1} + 1)^{-2}$ (at $m = 2$, the deadlock transition is continuous at $a = 1/4$).

The linear stability of any fixed point follows systematically from the Jacobian of the discrete-time map~\eqref{eq1}. Differentiating $p_{i,n+1}$ with respect to $p_{j,n}$ expresses the $m \times m$ Jacobian as a diagonal matrix minus a rank-1 matrix:
\begin{equation}
\label{eq6}
J_{ij} \equiv \frac{\partial p_{i,n+1}}{\partial p_{j,n}} = \mu_i \delta_{ij} - 2(p_i - a_i)p_j, \qquad
\mu_i = 1 + 2(1 - A_{\mathrm{tot}})p_i - S_2 .
\end{equation}
At a fixed point, $S_2 = (1 - A_{\mathrm{tot}})x$, so $\mu_i = 1 + (1 - A_{\mathrm{tot}})(2p_i - x)$. Every column sums to the same constant $\sum_{i=1}^m J_{ij} = 1 - S_2$, which makes $(1, \dots, 1)$ a left eigenvector with eigenvalue $\lambda_0 = 1 - S_2$. This mode points off the simplex and is unphysical; the $(m - 1)$-dimensional tangent space of physical perturbations ($\sum_{i=1}^m \delta p_i = 0$) is invariant under $J$.

Applying the matrix determinant lemma for a diagonal plus rank-1 matrix gives the characteristic equation on $\mathbb{R}^m$ in closed form:
\begin{equation}
\label{eq7}
\det(\lambda I - J) = \left[\prod_{i=1}^m (\lambda - \mu_i)\right]\left(1 + 2\sum_{i=1}^m \frac{(p_i - a_i)p_i}{\lambda - \mu_i}\right) = 0 .
\end{equation}
Factoring out the unphysical root $\lambda_0 = 1 - S_2$, a fixed point is linearly stable if all remaining $m - 1$ physical eigenvalues satisfy $|\lambda| < 1$.

Most eigenvalues can be read off directly from Eqs.~\eqref{eq6} and \eqref{eq7} without expanding the determinant. First, any extinct pure-floater faction ($a_i = 0,\; p_i = 0$) has $(p_i - a_i)p_i = 0$ and decouples from the rest of the system with transverse eigenvalue $\lambda = 1 - S_2 \in [0, 1)$. An extinct floating opinion is therefore always transversely stable and cannot revive from small perturbations. Second, consider a group of $q \ge 2$ surviving factions sharing the same inflexible share and the same fixed-point value $p_*$, and hence the same $\mu_*$. Any antisymmetric perturbation within this group ($\sum \delta p_i = 0$ over the group) automatically satisfies $\sum_j p_j \delta p_j = 0$, giving an exact eigenvalue $\lambda = \mu_*$ of multiplicity $q - 1$. For surviving pure-floater factions ($a_i = 0,\; p_i = x$) and symmetric inflexible factions ($a_i = a,\; p_i = p_\pm$), the antisymmetric mode eigenvalues are
\begin{equation}
\label{eq8}
\lambda_\perp = 1 + S_2, \qquad
\mu_\pm = 1 \pm (1 - A_{\mathrm{tot}})\sqrt{x(x - 4a)} .
\end{equation}
Modes between $s \ge 2$ surviving pure-floater factions are always unstable, with $\lambda_\perp > 1$ of multiplicity $s - 1$. Among symmetric inflexible factions, antisymmetric modes on the $p_+$ branch ($k_+ \ge 2$) are unstable ($\mu_+ > 1$), whereas those on the $p_-$ branch ($k_- \ge 2$) satisfy $0 \le 1 - S_2 < \mu_- \le 1$ and remain strictly stable for $x > 4a$ without period doubling, reaching $\mu_- = 1$ at the branch point $x = 4a$.

At the fully symmetric deadlock fixed point where every faction holds the same inflexible share $a$ ($k = m,\; p_i = 1/m$), all physical perturbations on the simplex satisfy $\sum_j p_j \delta p_j = 0$, so all $m - 1$ physical eigenvalues degenerate to
\begin{equation}
\label{eq9}
\lambda_{\mathrm{sym}} = 1 + \frac{1}{m} - 2a .
\end{equation}
Since feasibility requires $a \le 1/m$, we have $\lambda_{\mathrm{sym}} \ge 1 - 1/m \ge 0$, and the linear stability condition $|\lambda_{\mathrm{sym}}| < 1$ reduces immediately to $a > 1/(2m)$, i.e., total inflexible share $A_{\mathrm{tot}} = ma > 1/2$. The remaining symmetric (radial) eigenvalue crosses $\lambda = 1$ precisely where the discriminant of Eq.~\eqref{eq5} vanishes. Table~\ref{tab1} summarizes the four fundamental critical values for general $(m, k)$ obtained from Eq.~\eqref{eq5} and this stability analysis (a physical classification into menu-changing and channel-opening thresholds is given in Appendix~\ref{appa}).

\begin{table}[!htbp]
  \centering
  \small
  \caption{Unified formulas for four fundamental critical values in the general $m$-opinion Galam model ($r = 3$), their values at $m = 2, 3, 4$, and their leading $m \to \infty$ asymptotics. Rows 1, 2, and 4 follow from the vanishing discriminant of Eq.~\eqref{eq5} at $(s, k_+, k_-) = (s, 0, 1)$, $(1, 0, k)$, and $(0, 1, m - 1)$, respectively (numerical entries and large-$m$ limits use $s = m - 1$ in row 1 and $k = m - 1$ in row 2); row 3 follows from $\lambda_{\mathrm{sym}} < 1$ in Eq.~\eqref{eq9}.}
  \label{tab1}
  \renewcommand{\arraystretch}{1.3}
  \setlength{\tabcolsep}{3.5pt}
  \begin{tabularx}{\linewidth}{@{}>{\raggedright\arraybackslash}Xccccc@{}}
    \toprule
    Phenomenon & General formula ($r = 3$) & $m = 2$ & $m = 3$ & $m = 4$ & $m \to \infty$ \\
    \midrule
    Single-inflexible \textit{tertius gaudens} ($s$ balanced rivals) & $a_{\mathrm{cr}}(1, s)$ & $17.16\%$ & $10.10\%$ & $7.18\%$ & $\sim 1/(4m)$ \\
    $k$-faction cartel exclusion of a floater & $a_{\mathrm{cr}}(k, 1)$ & $17.16\%$ & $13.40\%$ & $11.11\%$ & $\sim 1/m$ \\
    Full-symmetry ($k = m$) deadlock stabilization & $1/(2m)$ & $25.00\%$ & $16.67\%$ & $12.50\%$ & $1/(2m)$ \\
    Full-symmetry ($k = m$) dominance collapse & $a_{\mathrm{cr}}(m - 2, 1)$ & $25.00\%$ & $17.16\%$ & $13.40\%$ & $\sim 1/m$ \\
    \bottomrule
  \end{tabularx}
\end{table}

\FloatBarrier

\section{Single-inflexible dynamics (\texorpdfstring{$k = 1$}{k = 1}): democratic dictatorship and minority breakthroughs}
\label{sec3}

When only opinion $A$ holds an inflexible core of size $a$ and the remaining $m - 1$ factions consist entirely of floaters ($k = 1$), substituting $(k_+, k_-) = (0, 1)$ and $(1, 0)$ into Eq.~\eqref{eq5} produces a pair of fixed points for each number $s = 1, \dots, m - 1$ of surviving floater factions. Their saddle-node thresholds are given by Eq.~\eqref{eq5cr} as $a_{\mathrm{cr}}(1, s) = (\sqrt{s + 1} + \sqrt{s})^{-2}$ (row 1 of Table~\ref{tab1}). For $m = 2$ ($s = 1$), only the democratic dictatorship threshold $a_{\mathrm{dict}} \equiv a_{\mathrm{cr}}(1, 1) = 3 - 2\sqrt{2} \approx 17.16\%$ exists. Extending to $m = 3$ and $m = 4$ introduces lower thresholds driven by opposition splits and changes finite-population robustness substantially. For large $m$ ($s = m - 1$), the lowest threshold scales as $a_{\mathrm{tg}}(m) = \bigl(\sqrt{m} + \sqrt{m - 1}\bigr)^{-2} = 1/(4m) + O(m^{-2})$, so $m\,a_{\mathrm{tg}}(m) \to 1/4$: even in a highly fragmented field, a single inflexible faction needs only one quarter of the mean opinion share $1/m$ to open the balanced-opposition channel.

\subsection{\textit{Tertius gaudens} and narrow basins in three opinions (\texorpdfstring{$m = 3$}{m = 3})}
\label{sec3a}

For $m = 3$ with $(a_A, a_B, a_C) = (a, 0, 0)$, sufficiently small $a$ yields seven real fixed points in the two-dimensional simplex: three stable points ($A$ unanimity $(1, 0, 0)$, $B$ dominance, and $C$ dominance), three saddles, and one interior unstable source. As $a$ increases, two saddle-node bifurcations reduce the total number of fixed points through $7 \to 5 \to 1$:
\begin{equation}
\label{eq10}
a_{\mathrm{tg}} \equiv a_{\mathrm{cr}}(1, 2) = 5 - 2\sqrt{6} \approx 10.10\%, \qquad
a_{\mathrm{dict}} \equiv a_{\mathrm{cr}}(1, 1) = 3 - 2\sqrt{2} \approx 17.16\% .
\end{equation}
At $a = a_{\mathrm{tg}}$, the interior unstable pair (source and saddle) on the $B = C$ symmetry line annihilates at
\begin{equation}
\label{eq11}
p_A^\star = 1 - \sqrt{\frac{2}{3}} \approx 18.35\%, \qquad
p_B^\star = p_C^\star = \frac{1}{\sqrt{6}} \approx 40.82\% ,
\end{equation}
opening a channel to $A$ unanimity when the opposing factions $B$ and $C$ are balanced. Following Simmel's analysis of triadic relations~\cite{simmel1908}, we call this the ``\textit{tertius gaudens}'' threshold. Above $a_{\mathrm{dict}}$, the boundary fixed points of $B$ and $C$ dominance disappear as well, and $A$ wins unanimously from every initial state.

In the phase space of the two-dimensional simplex $(p_A, p_B)$ (whose bifurcation branches coincide with the $s = 1, 2$ families in Fig.~\ref{fig1} below), trajectories starting on the left boundary $p_A = a$ for $a < a_{\mathrm{tg}}$ are blocked by the interior source and saddle and driven back toward $B$ or $C$ dominance. For $a_{\mathrm{tg}} < a < a_{\mathrm{dict}}$, a narrow channel opens along the $B = C$ symmetry line toward $A$ unanimity; it widens with $a$ until the entire simplex becomes the $A$-victory basin above $a_{\mathrm{dict}}$. Just above $a_{\mathrm{tg}}$, however, this channel is transversely unstable perpendicular to the $B = C$ line with eigenvalue $\lambda_\perp = 1 + S_2 > 1$ from Eq.~\eqref{eq8}. As a result, when opinion $A$ starts with no floaters ($p_{A,0} = a$), the deterministic $A$-victory window is extremely narrow (Table~\ref{tab2}): at $a = 12\%$, the initial $B : C$ split can deviate from $50 : 50$ by only $\pm 0.02$ percentage points (pp), at $a = 14\%$ by $\pm 0.77$~pp, and only near $a = 16\%$ ($\pm 4.14$~pp) does the window acquire a practical width.

\begin{table}[!htbp]
  \centering
  \small
  \caption{Deterministic range of initial $B : C$ ratios leading to opinion-$A$ victory in the three-opinion single-inflexible model ($m = 3, k = 1$) when initial support consists solely of inflexibles ($p_{A,0} = a$).}
  \label{tab2}
  \renewcommand{\arraystretch}{1.25}
  \setlength{\tabcolsep}{12pt}
  \begin{tabular}{cc}
    \toprule
    $A$ inflexible share $a$ & Initial $B : C$ ratio for $A$ victory \\
    \midrule
    $12\%$ & $49.98 : 50.02$ -- $50.02 : 49.98$ \\
    $14\%$ & $49.23 : 50.77$ -- $50.77 : 49.23$ \\
    $16\%$ & $45.86 : 54.14$ -- $54.14 : 45.86$ \\
    \bottomrule
  \end{tabular}
\end{table}

\subsection{Unintended \textit{divide et impera} and finite-\texorpdfstring{$N$}{N} stabilization in four opinions (\texorpdfstring{$m = 4$}{m = 4})}
\label{sec3b}

For $m = 4$, when only opinion $A$ holds inflexibles ($a$) while $B, C, D$ are pure floaters, small $a$ gives $2^4 - 1 = 15$ real fixed points in the three-dimensional simplex $\Delta_3$: four stable nodes (S), six saddles with one unstable direction (D1), four saddles with two unstable directions (D2), and one fully unstable source (U), with Poincar\'e--Hopf index $4 - 6 + 4 - 1 = 1$. Increasing $a$ drives three saddle-node bifurcations that reduce the fixed-point count through $15 \to 13 \to 7 \to 1$:
\begin{equation}
\label{eq12}
\begin{aligned}
a_{\mathrm{div}} &\equiv a_{\mathrm{cr}}(1, 3) = 7 - 4\sqrt{3} \approx 7.18\%, \qquad
a_{\mathrm{tg}} \equiv a_{\mathrm{cr}}(1, 2) = 5 - 2\sqrt{6} \approx 10.10\%, \\
a_{\mathrm{dict}} &\equiv a_{\mathrm{cr}}(1, 1) = 3 - 2\sqrt{2} \approx 17.16\% .
\end{aligned}
\end{equation}
The lowest critical value $a = a_{\mathrm{div}}$ is new to $m = 4$. On the three-way balanced axis $p_B = p_C = p_D$, the interior source U and saddle D2 annihilate at
\begin{equation}
\label{eq13}
p_A^\star = 1 - \frac{\sqrt{3}}{2} \approx 13.40\%, \qquad
p_B^\star = p_C^\star = p_D^\star = \frac{1}{2\sqrt{3}} \approx 28.87\% ,
\end{equation}
opening a channel for opinion $A$ to sweep the entire population whenever the other three factions are balanced. Because the minority gains dominance simply from the majority fracturing into three camps without deliberate division, we call this threshold ``unintended \textit{divide et impera}'' (four-way \textit{tertius gaudens}).

\begin{figure}[!htbp]
  \centering
  \includegraphics[width=0.85\textwidth]{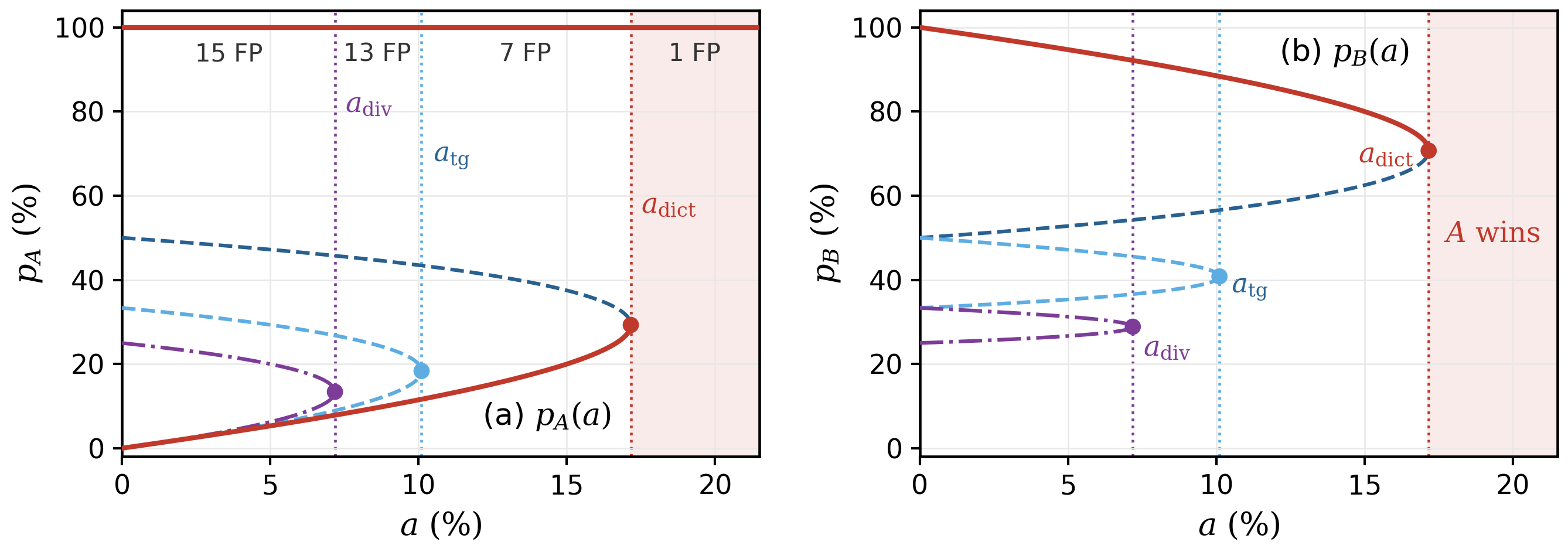}
  \caption{Bifurcation diagram for the four-opinion single-inflexible model ($m = 4, k = 1$): (a) inflexible share $p_A(a)$ and (b) floating share $p_B(a)$. Solid red: stable branches; dark- and light-blue dashed: $s = 1, 2$ unstable branches; purple dash-dotted: $s = 3$ interior branch ($p_B = p_C = p_D$); vertical dotted lines: critical values; light-red band: global $A$ victory.}
  \label{fig1}
\end{figure}

\begin{figure}[!htbp]
  \centering
  \includegraphics[width=0.90\textwidth]{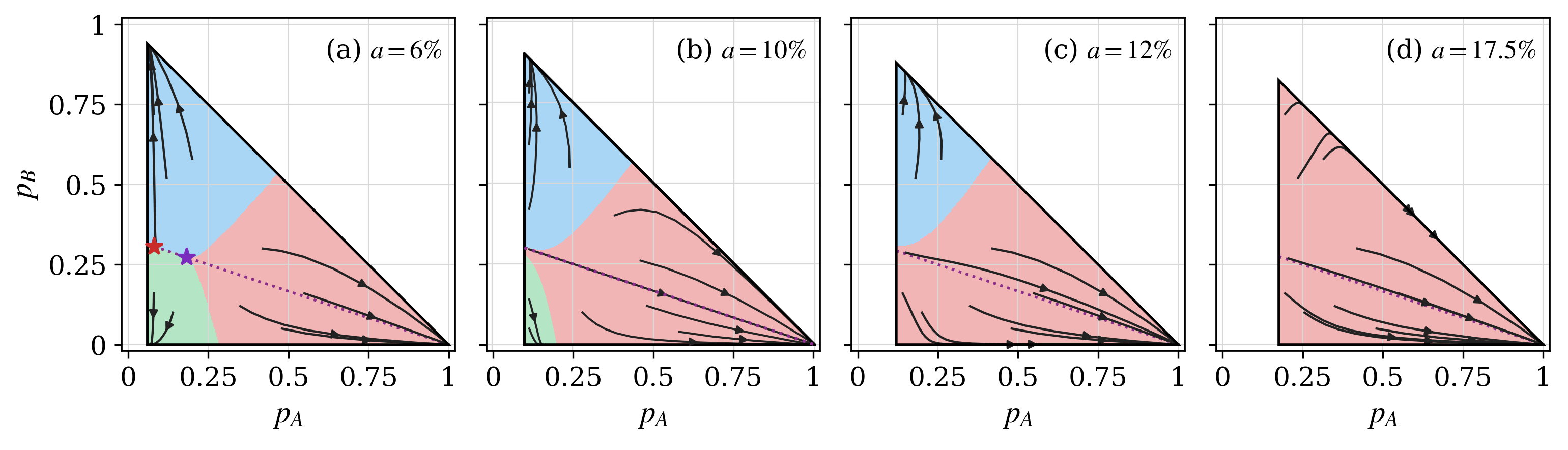}
  \caption{Phase-space trajectories for $m = 4, k = 1$ on the invariant plane $p_C = p_D = (1 - p_A - p_B)/2$ at (a) $a = 6.0\%$, (b) $10.0\%$, (c) $12.0\%$, and (d) $17.5\%$. Red: $A$ victory; blue: $B$ victory; green: $C, D$ coexistence/victory; purple dotted line: $p_B = p_C = p_D$ axis.}
  \label{fig2}
\end{figure}

Although the full state space is the three-dimensional simplex $\Delta_3$, the slice $p_C = p_D = (1 - p_A - p_B)/2$ where two floating factions remain equal is an exact invariant subspace of Eq.~\eqref{eq1}. Regions converging to a symmetric $C = D$ point within this slice (labeled below as $C, D$ coexistence/victory or $B = C$ victory regions) correspond in the full three-dimensional simplex to saddles with transverse instability~\eqref{eq8}, so any slight asymmetry breaks them into single-faction dominance by one of the two. Figure~\ref{fig1} shows the bifurcation diagrams for $p_A(a)$ and $p_B(a)$, and Fig.~\ref{fig2} displays the phase-space flows on the invariant plane $(p_A, p_B)$ across the four regimes. At $a = 6.0\%$ (Fig.~\ref{fig2}(a)), the source U (purple star) and saddle D2 (red star) sit on the $p_B = p_C = p_D$ axis, repelling all trajectories from $p_A = a$ toward $B$ or $C = D$ dominance. At $a = 10.0\%$ (Fig.~\ref{fig2}(b)), U and D2 have annihilated, opening a thin channel to $A = 100\%$ along the axis, while the saddle pair on the $p_B = 0$ edge ($B$-extinction face) keeps the $C = D$ region in the lower-left corner. At $a = 12.0\%$ (Fig.~\ref{fig2}(c)), above $a_{\mathrm{tg}} = 10.10\%$, the $p_B = 0$ edge barrier vanishes as well, eliminating the $C = D$ region and merging the lower half-plane into the $A$-victory basin. Finally, at $a = 17.5\%$ (Fig.~\ref{fig2}(d)), the $B$-dominance fixed point disappears and the entire slice converges to $A = 100\%$.

\begin{figure}[!htbp]
  \centering
  \includegraphics[width=0.675\textwidth]{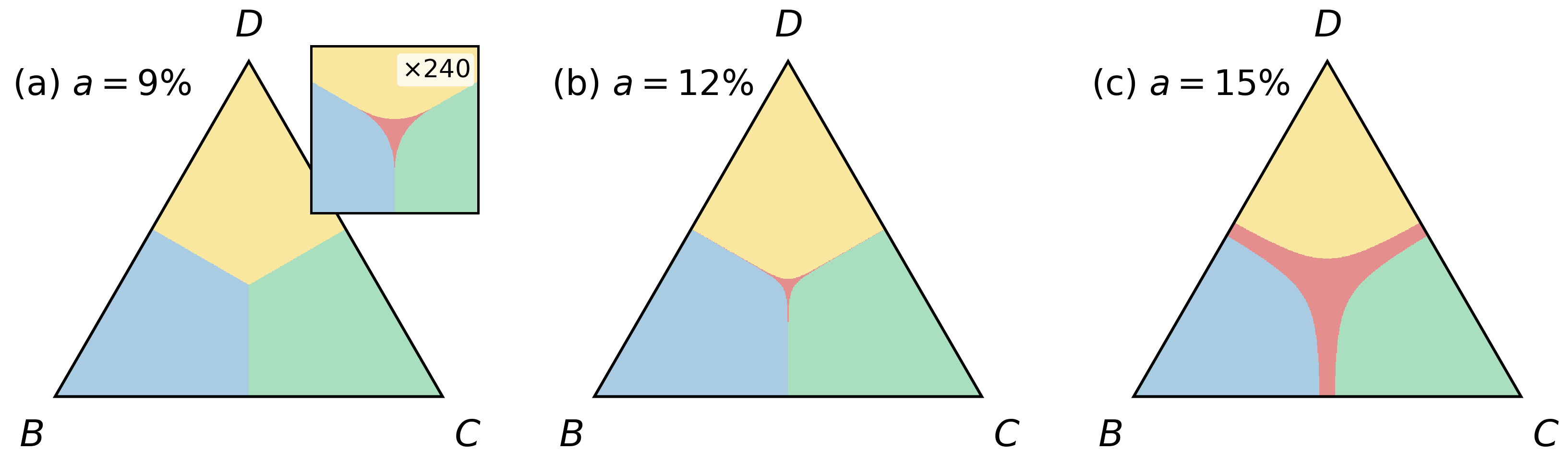}
  \caption{Basin-of-attraction maps on the boundary face $p_{A,0} = a$ for $m = 4, k = 1$ at (a) $a = 9.0\%$ (with $\times 240$ central inset), (b) $12.0\%$, and (c) $15.0\%$. Red, blue, green, and yellow denote the $A$, $B$, $C$, and $D$ basins, respectively.}
  \label{fig3}
\end{figure}

Figure~\ref{fig3} tracks the $A$-victory basin on the boundary face $p_{A,0} = a$ where opinion $A$ initially has no floaters. In the interval $a_{\mathrm{div}} < a < a_{\mathrm{tg}}$ ($a = 9.0\%$ in Fig.~\ref{fig3}(a)), the open channel runs along the codimension-2 axis $p_B = p_C = p_D$ with transverse instability eigenvalue $\lambda_\perp = 1 + S_2 \approx 1.25\text{--}1.30$ from Eq.~\eqref{eq8}, confining the $A$ basin to a tiny central island of area below $0.001\%$. Once $a$ crosses $a_{\mathrm{tg}} = 10.10\%$, the three two-faction balance channels ($B = C$, $C = D$, and $D = B$) open simultaneously and form a star-shaped basin. Moreover, for $m = 4$, the band $a = 11\text{--}13\%$ lies well above the first threshold $a_{\mathrm{div}} = 7.18\%$, relieving critical slowing down and roughly doubling the convergence rate from the center relative to $m = 3$.

This contrast stands out clearly in finite-$N$ agent simulations (Table~\ref{tab3}), where at each step $N$ agents are partitioned randomly into $N/3$ triads, updated synchronously, and iterated until all floaters converge to a single faction, starting from $p_{A,0} = a$ with the remaining opinions split equally. Reflecting the narrow deterministic window of Table~\ref{tab2}, the $m = 3$ win rate at $a = 11\text{--}12\%$ stays at $0\text{--}5\%$ even for $N = 12000$, pushing the effective finite-population threshold up to $14\text{--}15\%$. For $m = 4$, although $a_{\mathrm{div}} = 7.18\%$ itself is washed out by stochastic noise, it provides a lower buffer interval that absorbs fluctuations: at $N = 3000$, the win rate already reaches $55.2\%$ at $a = 11\%$ and $93.5\%$ at $a = 12\%$. At $a = 15\%$, opinion $A$ wins with $95\text{--}100\%$ probability regardless of whether the remaining three factions start in a two-way split ($50 : 50 : 0$), a three-way tie ($33 : 33 : 33$), or with a $5$~pp leader ($40 : 35 : 25$).

\begin{table}[!htbp]
  \centering
  \small
  \caption{Win probability of opinion $A$ in finite populations ($N = 300, 1200, 3000, 12000$) starting from $p_{A,0} = a$ with equal shares among the remaining factions, comparing $m = 3$ and $m = 4$. Each entry is based on $200\text{--}400$ runs (maximum binomial standard error $\approx 2.5\text{--}3.5$~pp), with convergence defined as all floaters adopting a single faction.}
  \label{tab3}
  \renewcommand{\arraystretch}{1.25}
  \setlength{\tabcolsep}{7pt}
  \begin{tabular}{ccccc}
    \toprule
    & \multicolumn{4}{c}{Win probability of opinion $A$ ($m = 3$ / $m = 4$)} \\
    \cmidrule(lr){2-5}
    $A$ inflexibles $a$ & $N = 300$ & $N = 1200$ & $N = 3000$ & $N = 12000$ \\
    \midrule
    $9\%$  & $0.0\%$ / $0.2\%$  & $0.0\%$ / $0.0\%$   & $0.0\%$ / $0.0\%$   & $0.0\%$ / $0.5\%$ \\
    $10\%$ & $0.0\%$ / $3.0\%$  & $0.0\%$ / $5.5\%$   & $0.0\%$ / $11.8\%$  & $0.0\%$ / $30.0\%$ \\
    $11\%$ & $0.5\%$ / $10.8\%$ & $0.5\%$ / $34.8\%$  & $0.2\%$ / $55.2\%$  & $0.0\%$ / $92.5\%$ \\
    $12\%$ & $2.0\%$ / $39.0\%$ & $2.8\%$ / $76.0\%$  & $3.5\%$ / $93.5\%$  & $5.0\%$ / $100.0\%$ \\
    $13\%$ & $8.5\%$ / $65.5\%$ & $17.0\%$ / $98.0\%$ & $20.8\%$ / $100.0\%$ & $42.0\%$ / $100.0\%$ \\
    $14\%$ & $22.0\%$ / $90.2\%$ & $43.8\%$ / $100.0\%$ & $66.0\%$ / $100.0\%$ & $90.5\%$ / $100.0\%$ \\
    $15\%$ & $49.0\%$ / $99.0\%$ & $83.8\%$ / $100.0\%$ & $98.0\%$ / $100.0\%$ & $100.0\%$ / $100.0\%$ \\
    \bottomrule
  \end{tabular}
\end{table}

\FloatBarrier

\section{Two-inflexible dynamics (\texorpdfstring{$k = 2$}{k = 2}): Duverger thresholds and implicit exclusion}
\label{sec4}

When two factions $A$ and $B$ hold inflexible shares $(a, b)$ and the remaining $m - 2$ opinions consist purely of floaters, the dynamics generates spontaneous exclusion of new entrants. At $m = 2$ ($k = 2$), two competing inflexible camps simply undergo a continuous supercritical pitchfork bifurcation at $a = 1/4 = 25.0\%$ into the $A\text{--}B$ deadlock $(1/2, 1/2)$. For $m \ge 3$, floating challengers are eliminated at inflexible shares far below $25.0\%$.

\subsection{Duverger threshold and \textit{tertius miserabilis} in three opinions (\texorpdfstring{$m = 3$}{m = 3})}
\label{sec4a}

In the symmetric three-opinion model ($a_A = a_B = a$, $a_C = 0$), increasing $a$ reduces the fixed-point count through $7 \to 5 \to 3 \to 1$ (matching the $s = 0, 1$ branches in Fig.~\ref{fig4} below):
\begin{equation}
\label{eq14}
a_{\mathrm{pf}} = \frac{1}{8} = 12.50\%, \qquad
a_{\mathrm{sD}} \equiv a_{\mathrm{cr}}(2, 1) = 1 - \frac{\sqrt{3}}{2} \approx 13.40\%, \qquad
a_{\mathrm{lock}}(2) = \frac{1}{4} = 25.00\% .
\end{equation}
At $a = 1/8$, two asymmetric saddles merge with the interior saddle on the $A = B$ symmetry line in a pitchfork bifurcation. Then, at $a = a_{\mathrm{sD}}$, the stable $C$-dominance fixed point $p_A^\star = p_B^\star = \bigl(1 + 2a - \sqrt{1 - 8a + 4a^2}\bigr)/6$ and the interior saddle annihilate in a saddle-node bifurcation. For $a > 13.40\%$, even if roughly $73\%$ of the population ($1 - 2a_{\mathrm{sD}} \approx 73.2\%$) initially supports opinion $C$, opinion $C$ dies out unconditionally and the system locks into two-faction dominance by $A$ or $B$. Because a third force is excluded here without institutional barriers or explicit collusion, we call this critical value the ``Duverger threshold'' (or ``strong Duverger threshold'' when contrasted with $m = 4$ below), by analogy with electoral-system theory~\cite{duverger1954} and cartel-party theory~\cite{katz1995}, and refer to the regime of unavoidable third-opinion extinction as ``\textit{tertius miserabilis}.'' On the two-dimensional simplex $(p_A, p_B)$, the basins evolve from $a < 1/8$ (7 FP) and $1/8 < a < a_{\mathrm{sD}}$ (5 FP, with the $C$ basin shrinking into the lower-left corner) to $A$--$B$ bistability with $C$ eliminated for $a_{\mathrm{sD}} < a < 1/4$ (3 FP), before the $A$- and $B$-dominance attractors merge continuously into the $(1/2, 1/2, 0)$ deadlock for $a > 25.0\%$ (1 FP).

Extending to the general asymmetric two-inflexible plane $(a, b, 0)$ with $p \equiv p_A$ and $q \equiv p_B$, the fixed points split into a $C = 0$ boundary family (A) and a $C > 0$ interior family (B), governed respectively by cubic and quartic algebraic equations:
\begin{align}
\label{eq15}
F_A(p; a, b) &= 2p^3 + (b - a - 3)p^2 + (2a + 1)p - a = 0, \qquad q = 1 - p, \\
\label{eq16}
F_B(p; a, b) &= 6p^4 + (b - 5a - 5)p^3 + (a^2 - ab + 7a + 1)p^2 - 2a(a + 1)p + a^2 = 0 .
\end{align}
Let $D_A(a, b)$ and $D_B(a, b)$ denote the discriminants of Eqs.~\eqref{eq15} and \eqref{eq16} with respect to $p$. The loci $D_A(a, b) = 0$ and $D_B(a, b) = 0$ define two codimension-1 bifurcation curves. The curve $D_A = 0$ joins $17.16\%$ on both coordinate axes to the cusp $(25\%, 25\%)$ on the diagonal. The outer branch of $D_B = 0$ joins $17.16\%$ on both axes to the strong Duverger point $(13.40\%, 13.40\%)$, while its inner branch joins the \textit{tertius gaudens} threshold $10.10\%$ on both axes to the diagonal cusp $(12.50\%, 12.50\%)$. Together they partition the $(a, b)$ plane into four regions (7, 5, 3, and 1 FP; Table~\ref{tab4}); implicit exclusion is thus structurally stable against symmetry breaking (these curves form the outer two loci $D_A = 0$ and $D_B = 0$, comprising three branches, in Fig.~\ref{fig6} below).

\begin{table}[!htbp]
  \centering
  \small
  \caption{Classification of fixed-point counts and stabilities across bifurcation regions in the asymmetric three-opinion two-inflexible model $(a, b, 0)$. S denotes stable nodes, D saddles, and U unstable sources.}
  \label{tab4}
  \renewcommand{\arraystretch}{1.25}
  \setlength{\tabcolsep}{3.5pt}
  \begin{tabularx}{\linewidth}{@{}lccc>{\raggedright\arraybackslash}X@{}}
    \toprule
    Region & Family (A) ($C = 0$) & Family (B) ($C > 0$) & Total (breakdown) & Asymptotic behavior \\
    \midrule
    Region 7 FP & 3 (2S + 1D) & 4 (1S + 2D + 1U) & 7 (3S, 3D, 1U) & Tristability of three opinions \\
    Region 5 FP & 3 (2S + 1D) & 2 (1S + 1D) & 5 (3S, 2D) & Tristability (reduced interior barrier) \\
    Region 3 FP & 3 (2S + 1D) & 0 & 3 (2S, 1D) & $A$--$B$ bistability ($C$ extinct) \\
    Region 1 FP & 1 (1S) & 0 & 1 (1S) & Single-state convergence ($C$ extinct) \\
    \bottomrule
  \end{tabularx}
\end{table}

\subsection{Weak Duverger threshold and triply nested \texorpdfstring{$(a, b, 0, 0)$}{(a, b, 0, 0)} structure in four opinions (\texorpdfstring{$m = 4$}{m = 4})}
\label{sec4b}

\begin{figure}[!htbp]
  \centering
  \includegraphics[width=0.85\textwidth]{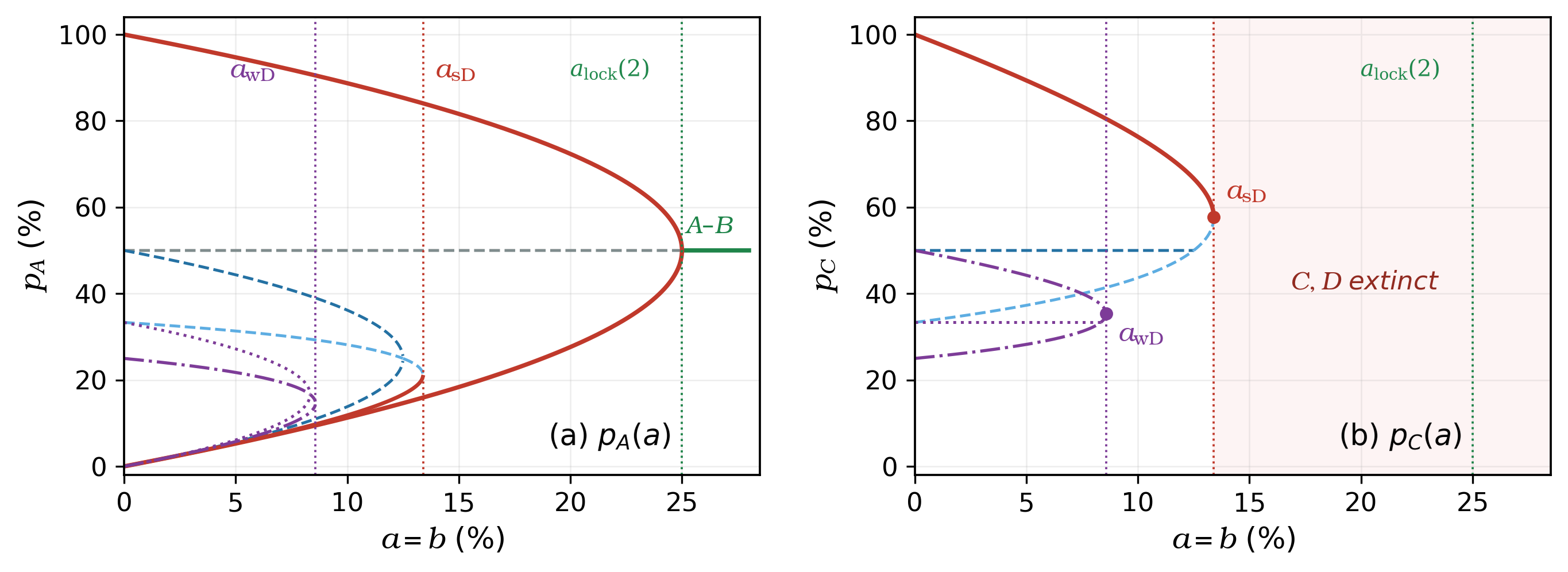}
  \caption{Bifurcation diagram for $m = 4, k = 2$ ($a = b$): (a) $p_A(a)$ and (b) $p_C(a)$. Conventions as in Fig.~\ref{fig1}, with solid green for $A\text{--}B$ deadlock and purple for the $s = 2$ interior family.}
  \label{fig4}
\end{figure}

In the symmetric four-opinion two-inflexible model ($a_A = a_B = a$, $a_C = a_D = 0$), increasing $a$ reduces the total number of fixed points through $15 \to 13 \to 11 \to 7 \to 3 \to 1$ (Fig.~\ref{fig4}). The boundary $s = 1$ family reproduces the same strong Duverger threshold $a_{\mathrm{sD}} = 1 - \sqrt{3}/2 \approx 13.40\%$ as $m = 3$, along with the pitchfork bifurcation at $a_{\mathrm{pf}} = 1/8 = 12.50\%$ and the $A\text{--}B$ deadlock at $a_{\mathrm{lock}}(2) = 1/4 = 25.0\%$.

In the $s = 2$ interior family unique to $m = 4$, a pitchfork bifurcation at $a = 1/12 \approx 8.33\%$ is followed by
\begin{equation}
\label{eq17}
a_{\mathrm{wD}} \equiv a_{\mathrm{cr}}(2, 2) = \frac{3}{2} - \sqrt{2} \approx 8.58\%, \qquad 2a_{\mathrm{wD}} = 3 - 2\sqrt{2} \approx 17.16\% ,
\end{equation}
where the interior fixed-point pair on the $C = D$ symmetry line undergoes saddle-node annihilation at $p_A^\star = p_B^\star = (2 - \sqrt{2})/4 \approx 14.64\%$ and $p_C^\star = p_D^\star = \sqrt{2}/4 \approx 35.36\%$. The combined inflexible share $2a_{\mathrm{wD}}$ coincides exactly with the binary democratic dictatorship threshold because, on the invariant subspace $\{p_A = p_B = p,\; p_C = p_D = x\}$, setting $P = p_A + p_B = 2p$ and $A_{\mathrm{tot}} = 2a$ yields $S_2 = \frac{1}{2}\bigl(P^2 + (1 - P)^2\bigr)$, reducing Eq.~\eqref{eq1} to the two-opinion map slowed by a factor of $1/2$:
\begin{equation}
\label{eq18}
P_{n+1} - P_n = \frac{1}{2}\Bigl[(1 - A_{\mathrm{tot}})P_n^2 - (P_n - A_{\mathrm{tot}})\bigl(P_n^2 + (1 - P_n)^2\bigr)\Bigr] .
\end{equation}
More generally, when two established factions confront $s$ split floating challengers ($m = 2 + s$), the threshold for simultaneously eliminating balanced challengers is
\begin{equation}
\label{eq19}
a_{\mathrm{cr}}(2, s) = \bigl(\sqrt{s + 2} + \sqrt{s}\bigr)^{-2} = \frac{s + 1 - \sqrt{s(s + 2)}}{2} ,
\end{equation}
which gives $13.40\%$ for $s = 1$, $8.58\%$ for $s = 2$, $6.35\%$ for $s = 3$, and $5.05\%$ for $s = 4$. Whereas the strong Duverger threshold $13.40\%$ eliminates even a monolithic third challenger, $8.58\%$ is the ``weak Duverger threshold'' at which two established camps act as a combined $17.16\%$ bloc to eliminate two divided challengers together. As $s \to \infty$, Eq.~\eqref{eq19} gives $a_{\mathrm{cr}}(2, s) = 1/(2s) + O(s^{-2})$, so the combined share $2a_{\mathrm{cr}}(2, s) \sim 1/s$ scales inversely with the number of split challengers.

\begin{figure}[!htbp]
  \centering
  \includegraphics[width=0.90\textwidth]{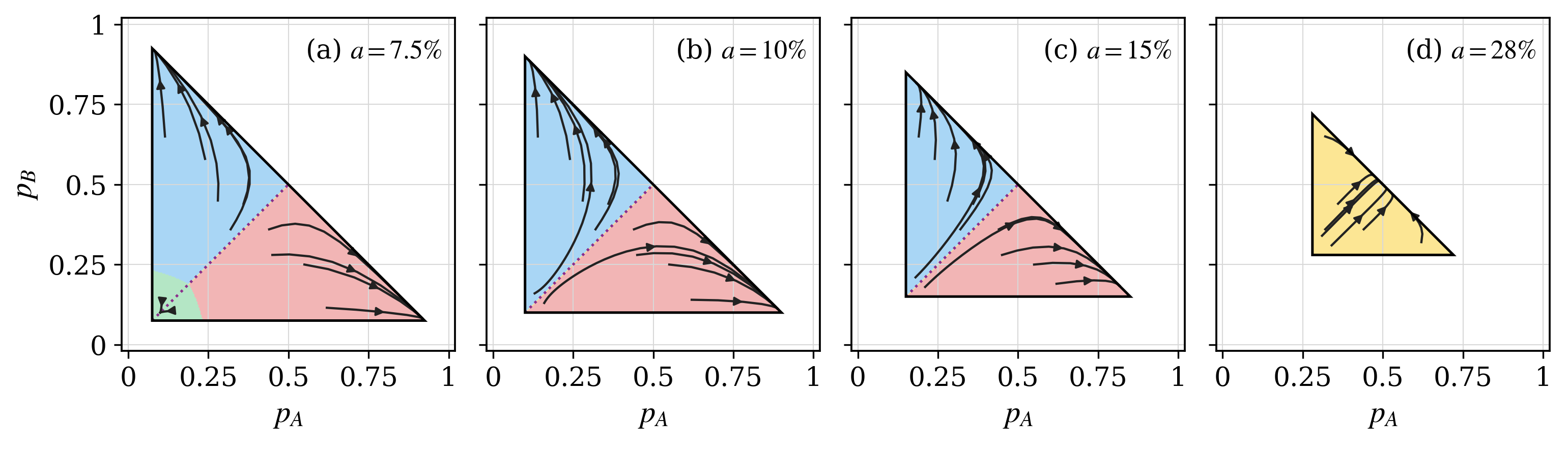}
  \caption{Phase-space trajectories for $m = 4, k = 2$ ($a = b$) on the $p_C = p_D$ plane at (a) $a = 7.5\%$, (b) $10.0\%$, (c) $15.0\%$, and (d) $28.0\%$. Colors as in Fig.~\ref{fig2}, with yellow denoting $A\text{--}B$ deadlock.}
  \label{fig5}
\end{figure}

Figure~\ref{fig5} shows the phase-space trajectories on the invariant plane $p_C = p_D$, and Table~\ref{tab5} reports the finite-$N$ joint exclusion probability of $C$ and $D$. Starting from $p_A = p_B = a$ with $p_C = p_D$, an inflexible share of $a = 12\%$ (total $24\%$) already excludes $C$ and $D$ simultaneously with probability $94.3\%$ at $N = 3000$ and $100\%$ at $N = 12000$.

\begin{table}[!htbp]
  \centering
  \small
  \caption{Deterministic $C : D$ joint-exclusion width (fraction of the initial $C : D$ line segment on $p_A = p_B = a$ leading to simultaneous extinction of $C$ and $D$) and finite-$N$ joint-exclusion probability in the symmetric four-opinion two-inflexible model ($m = 4, k = 2$). Update protocol and convergence criterion match Table~\ref{tab3}.}
  \label{tab5}
  \renewcommand{\arraystretch}{1.25}
  \setlength{\tabcolsep}{7pt}
  \begin{tabular}{cccccc}
    \toprule
    $a$ (total $2a$) & Deterministic $C : D$ width & $N = 300$ & $N = 1200$ & $N = 3000$ & $N = 12000$ \\
    \midrule
    $10.0\%$ ($20\%$) & $0.05\%$  & $2.0\%$  & $2.3\%$  & $3.0\%$   & $8.7\%$ \\
    $11.0\%$ ($22\%$) & $0.80\%$  & $15.7\%$ & $26.3\%$ & $33.7\%$  & $57.3\%$ \\
    $12.0\%$ ($24\%$) & $3.69\%$  & $55.7\%$ & $75.0\%$ & $94.3\%$  & $100.0\%$ \\
    $13.0\%$ ($26\%$) & $11.87\%$ & $90.3\%$ & $99.7\%$ & $100.0\%$ & $100.0\%$ \\
    \bottomrule
  \end{tabular}
\end{table}

\begin{figure}[!htbp]
  \centering
  \includegraphics[width=0.4\textwidth]{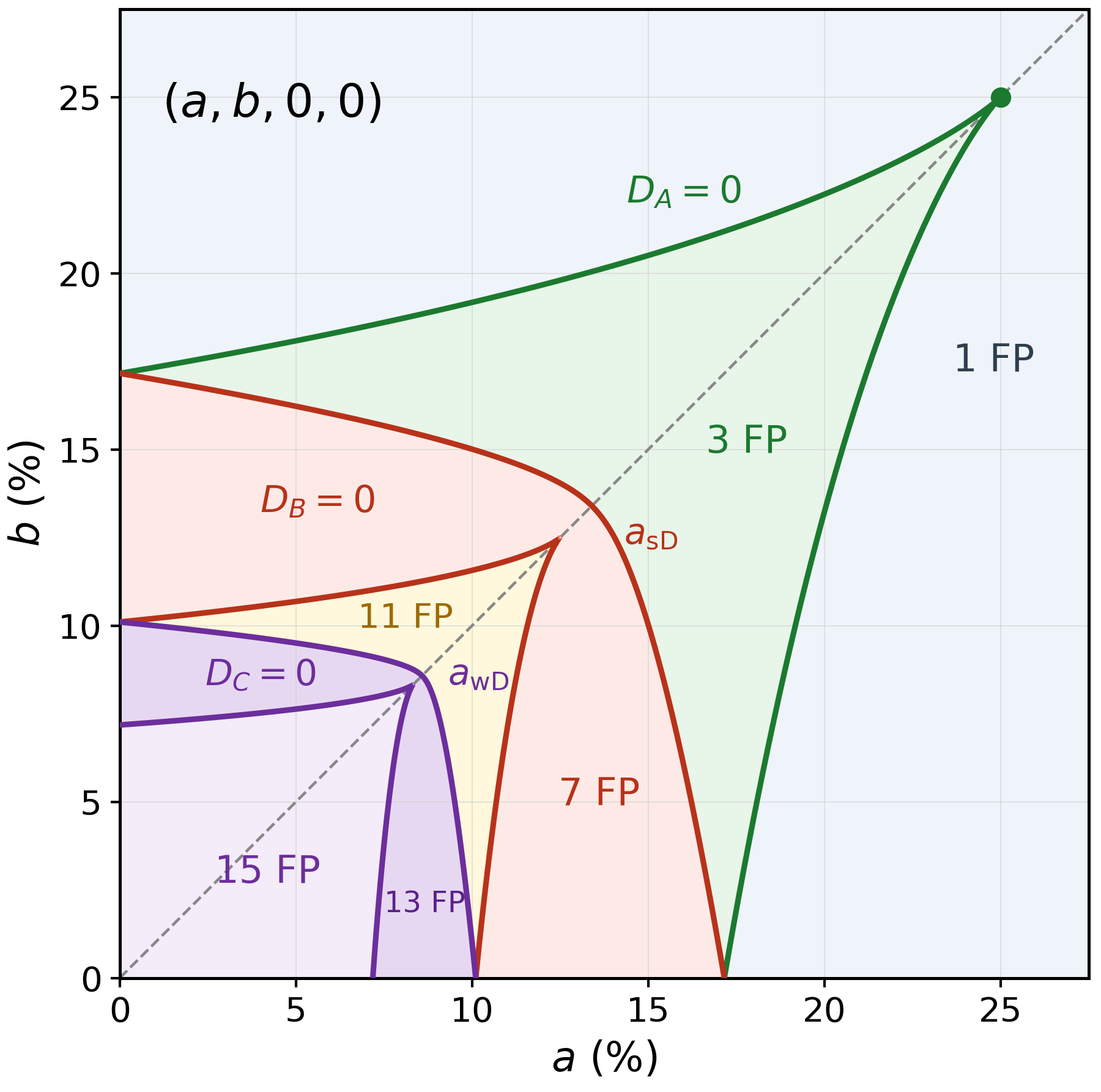}
  \caption{Two-parameter bifurcation diagram for the asymmetric two-inflexible model $(a, b, 0, 0)$ (gray dashed line: $a = b$; region labels: total real fixed points). Curves from outside to inside: green $D_A = 0$ [Eq.~\eqref{eq15}, $s = 0$], red $D_B = 0$ [Eq.~\eqref{eq16}, $s = 1$, matching $m = 3$ in Table~\ref{tab4}], and purple $D_C = 0$ [Eq.~\eqref{eq20}, $s = 2$].}
  \label{fig6}
\end{figure}

For unequal inflexible shares $(a, b, 0, 0)$, the $m = 3$ bifurcation curves $D_A(a, b) = 0$ ($s = 0$) and $D_B(a, b) = 0$ ($s = 1$) form the outer layers of a triply nested structure (Fig.~\ref{fig6}). In the $s = 2$ family ($p_C = p_D = x > 0$) new to $m = 4$, eliminating the square roots from $p_\pm(x; a) + p_\pm(x; b) + 2x = 1$ gives the quartic resultant
\begin{equation}
\label{eq20}
72x^4 + (18a + 18b - 102)x^3 + \bigl((a - b)^2 - 12a - 12b + 53\bigr)x^2 + (2a + 2b - 12)x + 1 = 0 .
\end{equation}
Its discriminant $D_C(a, b) = 0$ defines the innermost purple curve, connecting the single-inflexible thresholds $7.18\%$ and $10.10\%$ on the axes to the diagonal pitchfork cusp $(8.33\%, 8.33\%)$ and the weak Duverger point $(8.58\%, 8.58\%)$. This completes the unified $(a, b)$ phase diagram in which the fixed-point count steps down through $15 \to 13 \to 11 \to 7 \to 3 \to 1$.

\FloatBarrier

\section{Three-inflexible dynamics (\texorpdfstring{$k = 3$}{k = 3}): the one-third wall and onset of deadlock hysteresis}
\label{sec5}

When three factions hold inflexible cores ($k = 3$), two distinct regimes arise depending on whether a fourth floating opinion is present. At $m = 4$, the three established factions form an exact rational $1/9$ entry barrier against the fourth floating opinion. When no fourth opinion is present, either at $m = 3$ or on the invariant $D = 0$ boundary of $m = 4$, friction from three-way ties turns the deadlock transition from continuous to first order.

\subsection{Challenger exclusion in four opinions (\texorpdfstring{$m = 4$}{m = 4}): the one-third wall and cartel boundary}
\label{sec5a}

When factions $A, B, C$ each hold an inflexible share $a$ while opinion $D$ is purely floating ($m = 4, k = 3$), setting $s = 1, k_+ = 0, k_- = 3$ in Eq.~\eqref{eq5} gives $4x^2 - (5 - 9a)x + 1 = 0$. Its discriminant $9(1 - a)(1 - 9a) = 0$ yields an exact rational saddle-node threshold for the disappearance of the stable $D$-dominance fixed point:
\begin{equation}
\label{eq21}
a_{\mathrm{wall}} \equiv a_{\mathrm{cr}}(3, 1) = \frac{1}{9} \approx 11.11\% \quad \left(3a_{\mathrm{wall}} = \frac{1}{3}\right), \qquad
p_A^\star = p_B^\star = p_C^\star = \frac{1}{6}, \qquad p_D^\star = \frac{1}{2} .
\end{equation}
This rational value occurs because $k + 1 = 4$ is a perfect square in Eq.~\eqref{eq5cr} for $s = 1$, $a_{\mathrm{cr}}(k, 1) = (\sqrt{k + 1} + 1)^{-2}$ (Table~\ref{tab1}). The combined inflexible share of the three factions equals exactly $1/3$, forming the ``one-third wall.'' More generally, as $k \to \infty$, $a_{\mathrm{cr}}(k, 1) = k^{-1}\bigl(1 - 2/\sqrt{k} + O(k^{-1})\bigr)$, so the total cartel cost $k\,a_{\mathrm{cr}}(k, 1) = 1 - 2/\sqrt{k} + O(k^{-1})$ rises monotonically toward unity from below, crossing the deadlock-stabilization line $1/2$ at $k = 8$ ($m = 9$) and reversing the order of the two transitions for $m \ge 10$ (Appendix~\ref{appa}).

Even when roughly $67\%$ of the population ($1 - 3a_{\mathrm{wall}} = 2/3$) initially favors opinion $D$, crossing $a = 11.11\%$ eliminates $D$ completely because of the asymmetry of triad updates. A floating $D$ supporter converts whenever paired with two members of any one of $A, B, C$, whereas two $D$ supporters paired with one inflexible never convert that inflexible to $D$. Although $A, B, C$ compete with one another, they act in parallel as three one-way sinks draining floaters from $D$, forming an implicit three-party cartel without collusion or institutional rules~\cite{katz1995,olson1965}.

\begin{figure}[!htbp]
  \centering
  \includegraphics[width=0.85\textwidth]{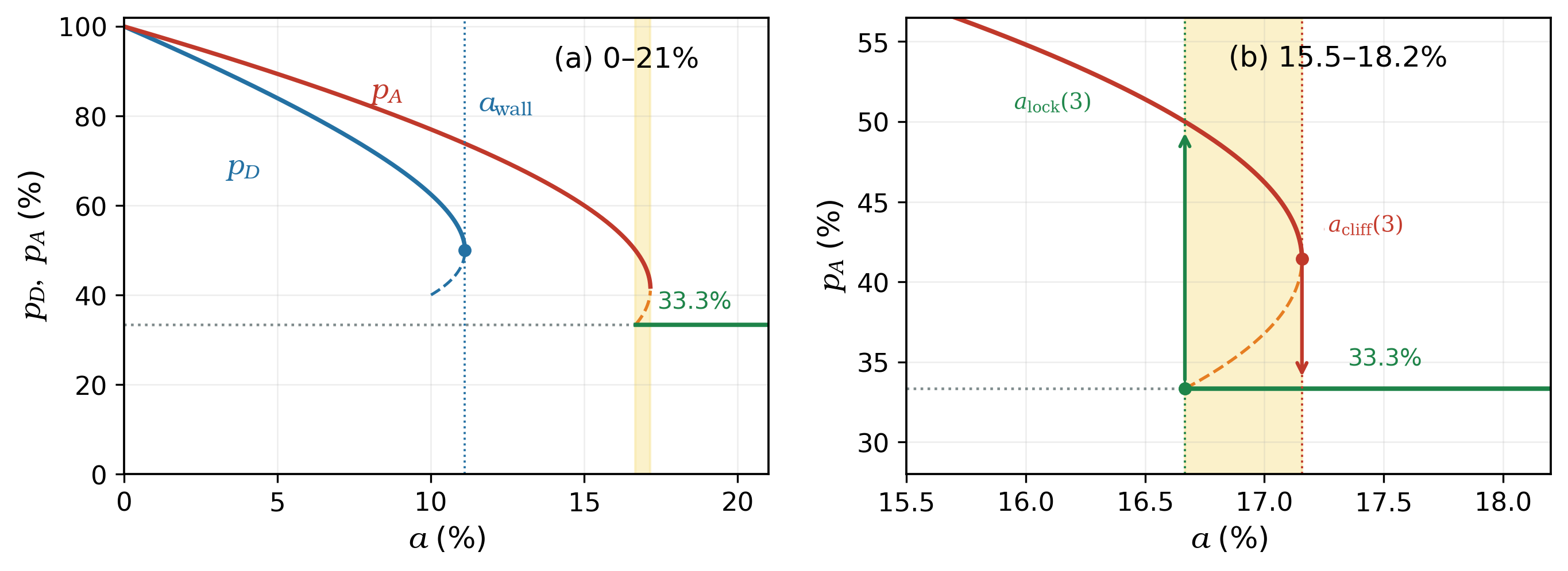}
  \caption{Bifurcation diagram for the symmetric three-inflexible model ($m = 4, k = 3$): (a) full view ($0\text{--}21\%$) and (b) enlargement of the three-party hysteresis window on the $D = 0$ boundary (yellow band, $16.67\text{--}17.16\%$). Blue solid/dashed: stable/unstable $p_D(a)$; red solid: stable single dominance; orange dashed: saddle; green solid: stable deadlock ($33.3\%$); gray dotted: unstable deadlock.}
  \label{fig7}
\end{figure}

\begin{figure}[!htbp]
  \centering
  \includegraphics[width=0.90\textwidth]{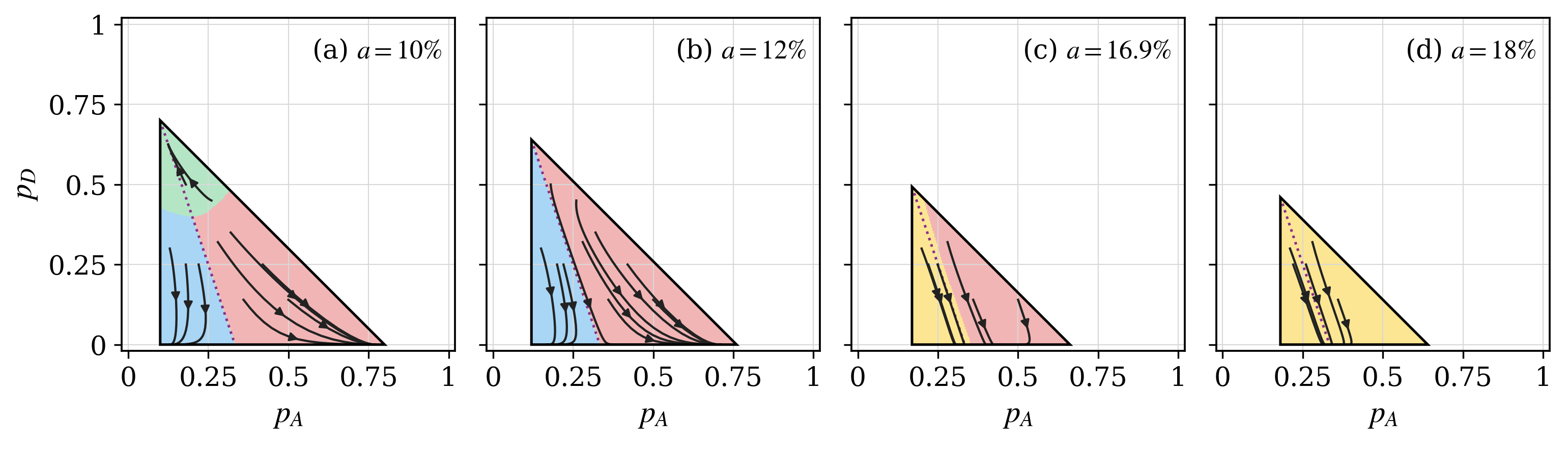}
  \caption{Phase-space trajectories for $m = 4, k = 3$ on the $p_B = p_C$ plane at (a) $a = 10.0\%$, (b) $12.0\%$, (c) $16.9\%$, and (d) $18.0\%$. Red: $A$, blue: $B = C$, green: $D$, yellow: three-way deadlock; purple dotted line: $A = B = C$ axis.}
  \label{fig8}
\end{figure}

\begin{figure}[!htbp]
  \centering
  \includegraphics[width=0.36\textwidth]{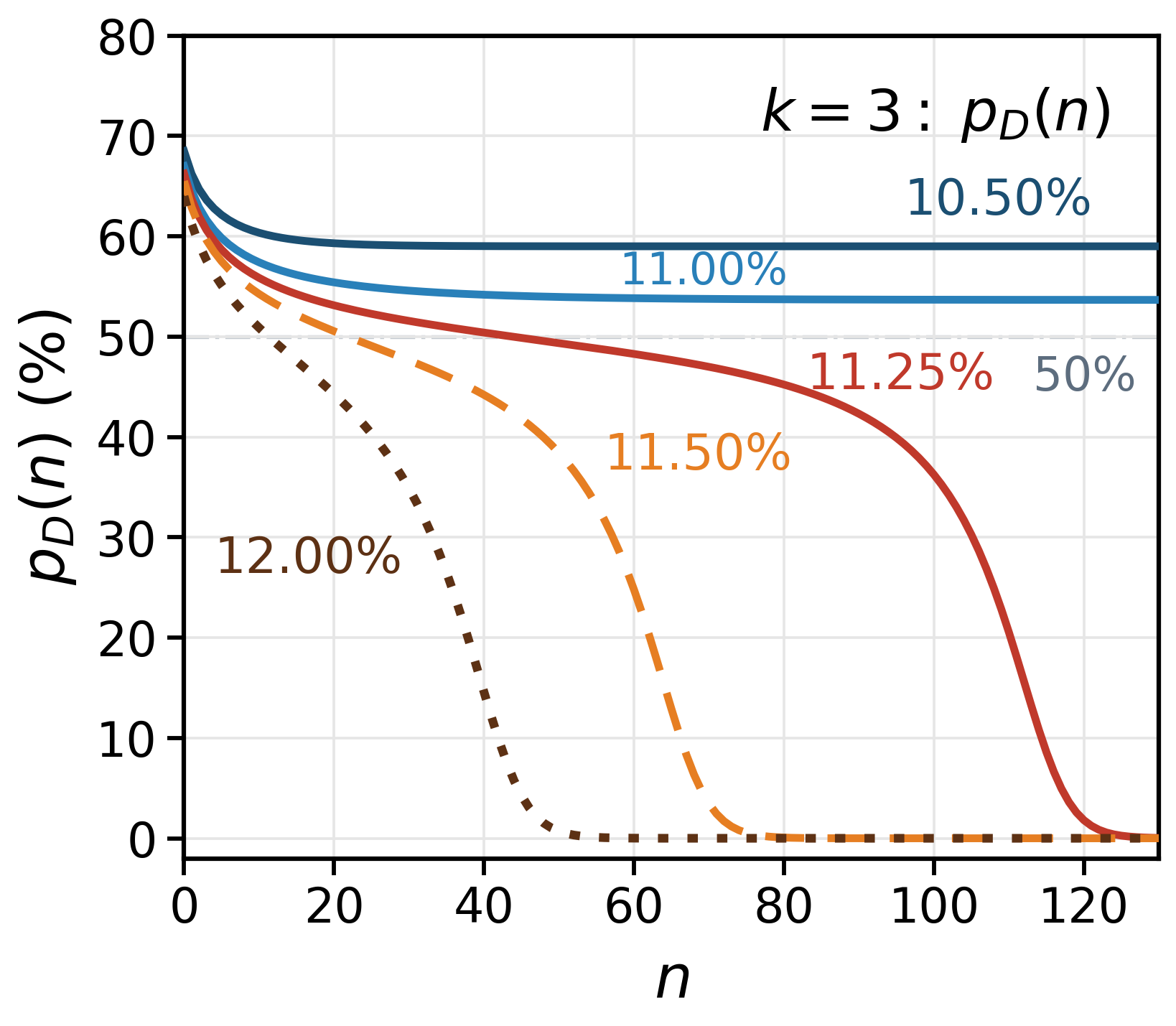}
  \caption{Time evolution $p_D(n)$ from maximal initial support ($p_{D,0} = 1 - 3a$) for $m = 4, k = 3$ at $a = 10.50\text{--}12.00\%$; the dash-dotted gray line marks the critical plateau $p_D^\star = 50\%$.}
  \label{fig9}
\end{figure}

Figure~\ref{fig7} presents the full bifurcation diagram for $m = 4, k = 3$ together with a magnification of the three-party hysteresis window on the $D = 0$ boundary (analyzed in Sec.~\ref{sec5b}). Figure~\ref{fig8} displays phase-space flows on the symmetric invariant plane $p_B = p_C$, and Fig.~\ref{fig9} shows the time evolution $p_D(n)$ from maximal initial support ($p_{D,0} = 1 - 3a$). Just above the threshold at $a = 11.25\%$, the trajectory lingers near the critical plateau $p_D^\star = 50\%$ (critical slowing down near the saddle-node ghost) before dropping rapidly to zero around step $100$. Because $a = 1/9$ destroys the stable attractor itself rather than an unstable pair, the transition stays sharp at finite $N$: for $N = 3000$ starting from $p_{D,0} = 1 - 3a$, the $D$-extinction rate jumps from $0.0\%$ at $a = 11.0\%$ to $83.5\%$ at $a = 11.2\%$ and $100.0\%$ at $a = 11.5\%$.

\FloatBarrier

\begin{figure}[!htbp]
  \centering
  \includegraphics[width=0.4\textwidth]{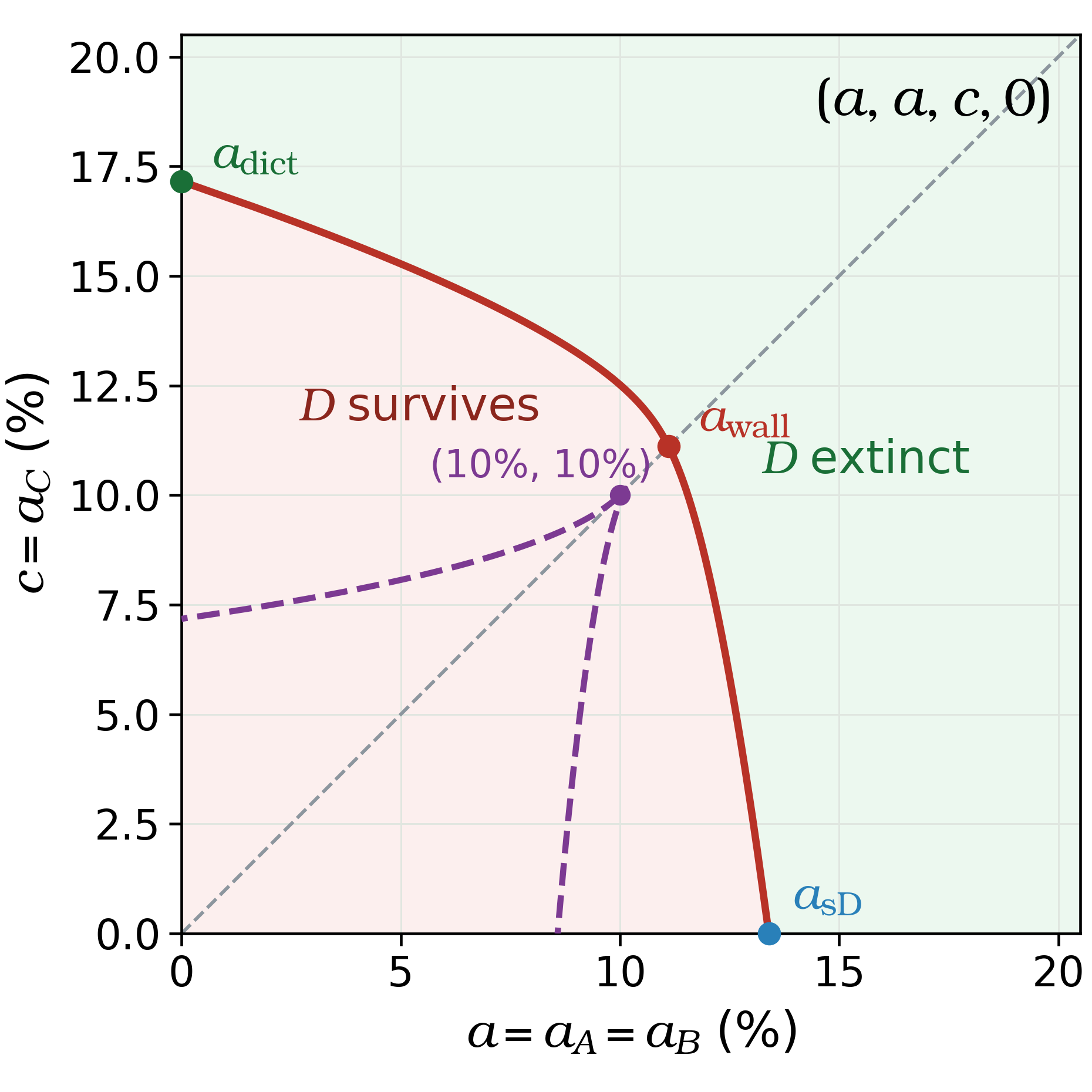}
  \caption{Two-parameter $(a, c)$ phase diagram for the semi-asymmetric three-inflexible model $(a, a, c, 0)$ (light red: $D$ survival; light green: $D$ extinction; gray dashed: $a = c$). Solid red: cartel boundary linking $a_{\mathrm{dict}}$, $a_{\mathrm{wall}}$, and $a_{\mathrm{sD}}$; purple dashed: unstable interior saddle-node locus meeting the diagonal at $(10\%, 10\%)$.}
  \label{fig10}
\end{figure}

To test unequal inflexible allocations among the three established factions, consider the semi-asymmetric configuration $(a_A, a_B, a_C, a_D) = (a, a, c, 0)$. On the symmetric slice $p_A = p_B$, fixed points with surviving opinion $D$ ($p_D = x > 0$) satisfy $2p_\pm(x; a) + p_\pm(x; c) + x = 1$, yielding the resultant
\begin{equation}
\label{eq22}
24x^4 + (44a + 14c - 50)x^3 + (16a^2 - 8ac + c^2 - 40a - 10c + 35)x^2 + (8a + 2c - 10)x + 1 = 0 .
\end{equation}
Figure~\ref{fig10} shows the resulting $(a, c)$ phase diagram. On the outer cartel boundary, a single smooth convex curve connects the $k = 1$ limit where $C$ acts alone $(0\%, 17.16\%)$, the $k = 3$ one-third wall $(11.11\%, 11.11\%)$, and the $k = 2$ strong Duverger limit $(13.40\%, 0\%)$. This upward convexity reflects a clear trade-off: spreading inflexibles across more factions increases the total inflexible cost $2a + c$ ($17.2\% \to 26.8\% \to 33.3\%$) while lowering the burden per faction. The inner purple dashed curve in Fig.~\ref{fig10} marks the saddle-node bifurcation of unstable interior fixed points and terminates at the diagonal branch-meeting point $(10\%, 10\%)$, just below the saddle-node at $5 - 2\sqrt{6} \approx 10.10\%$.

\FloatBarrier

\subsection{Onset of deadlock hysteresis in three opinions (\texorpdfstring{$m = 3$}{m = 3} and the \texorpdfstring{$D = 0$}{D = 0} boundary)}
\label{sec5b}

When all $m \ge 3$ surviving factions carry equal inflexible cores ($k = m$), the transition to deadlock changes from the continuous transition of $m = 2$ to a first-order transition. By Eq.~\eqref{eq9}, the $m$-way deadlock stabilizes at $a = 1/(2m)$ (total inflexibles $50\%$), whereas Eq.~\eqref{eq5} shows that single-faction dominance persists up to $(\sqrt{m - 1} + 1)^{-2} > 1/(2m)$ (Table~\ref{tab1}). Because the coexistence barrier stems directly from the friction of three-way ties $(A, B, C)$ in which no agent is persuaded, we call this phenomenon ``deadlock hysteresis.''

\begin{figure}[!htbp]
  \centering
  \includegraphics[width=0.90\textwidth]{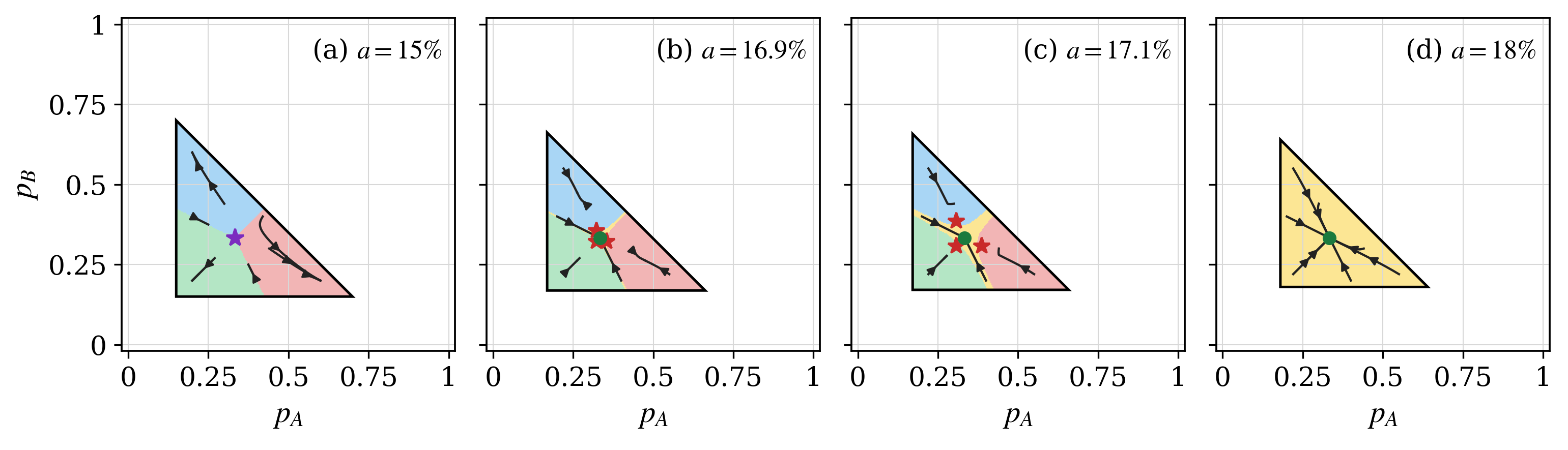}
  \caption{Phase-space trajectories on the simplex $(p_A, p_B)$ for $m = 3, k = 3$ at (a) $a = 15.0\%$, (b) $16.9\%$, (c) $17.1\%$, and (d) $18.0\%$. Red, blue, green: $A, B, C$ dominance; yellow: deadlock; purple/red stars: source and saddles.}
  \label{fig11}
\end{figure}

Its minimal realization is $m = 3, k = 3$, which coincides exactly with the transversely attracting $D = 0$ boundary of $m = 4, k = 3$ after $D$ goes extinct (bifurcation diagram in Fig.~\ref{fig7}(b)). The three-way deadlock $(1/3, 1/3, 1/3)$ stabilizes at $a_{\mathrm{lock}}(3) = 1/6 \approx 16.67\%$, while single dominance survives up to $a_{\mathrm{cliff}}(3) \equiv a_{\mathrm{cr}}(1, 1) = 3 - 2\sqrt{2} \approx 17.16\%$, opening a four-attractor hysteresis window of width $0.49$~pp. Raising $a$ past $17.16\%$ causes single dominance ($p_{\mathrm{dom}}^\star = \sqrt{2} - 1 \approx 41.4\%$) to collapse discontinuously to the $33.3\%$ three-way deadlock; lowering $a$ below $16.67\%$ destabilizes the deadlock and drives an abrupt jump to $50.0\%$ single dominance. Figure~\ref{fig11} illustrates the phase-space trajectories on the two-dimensional simplex $(p_A, p_B)$.

At $m = 3, k = 3$, however, this window is fragile under asymmetric perturbations $(a, a, c)$. On the side where one faction is slightly stronger ($c > a$), fixed points on the symmetry line $p_A = p_B = (1 - p_C)/2$ obey the cubic $-3p_C^3 + (4 - 4a + c)p_C^2 - (1 + 2c)p_C + c = 0$, and bistability ends at a triple-root cusp at $c - a \approx 0.10$~pp ($a \approx 17.28\%$, $c \approx 17.38\%$). On the side where two factions are stronger ($a > c$), the deadlock pitchfork curve $c = 3 - 8a - 1/(4a)$ is tangent to the dominance limit $c = 3 - 2\sqrt{2}$ at $a = \sqrt{2}/8 \approx 17.68\%$, closing the window at $a - c = 17\sqrt{2}/8 - 3 \approx 0.52$~pp (since $m = 3, k = 2$ has no deadlock hysteresis).

\FloatBarrier

\section{Four-inflexible dynamics (\texorpdfstring{$k = 4$}{k = 4}): five-attractor hysteresis and symmetry breaking}
\label{sec6}

When all four factions hold inflexible cores ($m = 4, k = 4$), the deadlock hysteresis window nearly doubles in width and acquires structural robustness against both finite-$N$ fluctuations and asymmetric perturbations.

\subsection{Dominance cliff, effective potential, and finite-\texorpdfstring{$N$}{N} persistence}
\label{sec6a}

\begin{figure}[!htbp]
  \centering
  \includegraphics[width=0.85\textwidth]{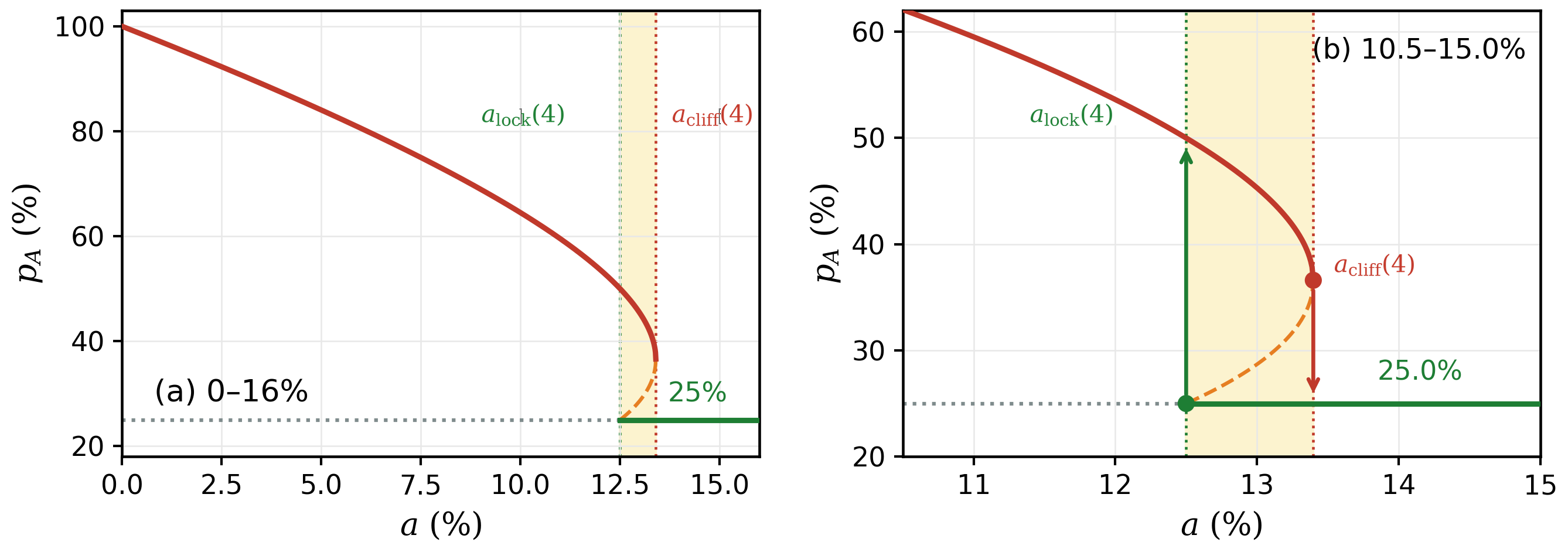}
  \caption{Bifurcation diagram for $m = 4, k = 4$: (a) full view ($0\text{--}16\%$) and (b) hysteresis window ($12.50\text{--}13.40\%$). Conventions as in Fig.~\ref{fig7}, with red/green arrows marking the collapse and reverse jump.}
  \label{fig12}
\end{figure}

\begin{figure}[!htbp]
  \centering
  \includegraphics[width=0.90\textwidth]{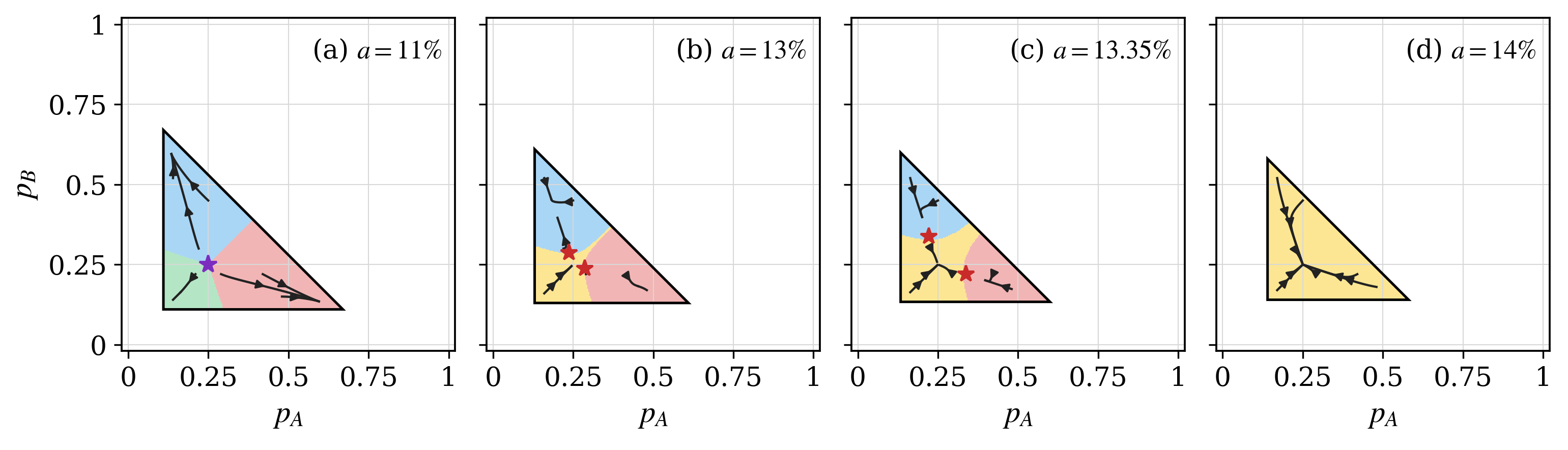}
  \caption{Phase-space trajectories for $m = 4, k = 4$ on the $p_C = p_D$ plane at (a) $a = 11.0\%$, (b) $13.0\%$, (c) $13.35\%$, and (d) $14.0\%$. Colors as in Fig.~\ref{fig5} (yellow: four-way deadlock).}
  \label{fig13}
\end{figure}

In the fully symmetric model ($a_A = a_B = a_C = a_D = a$; Figs.~\ref{fig12} and \ref{fig13}), there are $15$ fixed points in the simplex for $a < 1/8 = 12.50\%$: four stable single-dominance nodes (S), six two-leader saddles (D1), four three-leader saddles (D2), and the central four-way unstable source (U) at $(1/4, 1/4, 1/4, 1/4)$. At $a = 1/8 = 12.50\%$ (total inflexibles $4a = 50\%$), an $S_4$-symmetric bifurcation occurs in which all six D1 saddles and four D2 saddles collide at the center simultaneously: the six D1 saddles vanish, the four D2 saddles pass through the center to emerge as four lower-branch single-dominance D1 saddles, and the central four-way deadlock stabilizes. The total fixed-point count drops through $15 \to 9 \to 1$, preserving the Poincar\'e--Hopf index $1$ throughout. The four single-dominance attractors survive up to the limit given by Eq.~\eqref{eq5} ($s = 0, k_+ = 1, k_- = 3$),
\begin{equation}
\label{eq23}
a_{\mathrm{lock}}(4) = \frac{1}{8} = 12.50\%, \qquad a_{\mathrm{cliff}}(4) \equiv a_{\mathrm{cr}}(2, 1) = 1 - \frac{\sqrt{3}}{2} \approx 13.40\% \quad \left(4a_{\mathrm{cliff}}(4) \approx 53.59\%\right) ,
\end{equation}
creating a five-attractor hysteresis window over $4a \in (50.0\%, 53.59\%)$. At $a = a_{\mathrm{cliff}}(4)$, the single-dominance fixed points vanish at
\begin{equation}
\label{eq24}
p_{\mathrm{dom}}^\star = \frac{\sqrt{3} - 1}{2} \approx 36.60\%, \qquad
p_{\mathrm{min}}^\star = \frac{3 - \sqrt{3}}{6} \approx 21.13\% .
\end{equation}
A front-runner holding a $15.5$~pp lead over each rival collapses discontinuously to the $25.0\%$ four-way deadlock, a transition we call the ``dominance cliff.'' Conversely, reducing $a$ below $a_{\mathrm{lock}}(4) = 12.50\%$ destabilizes the four-way deadlock and triggers an abrupt jump to $50.0\%$ single dominance. Even right before collapse at $a = 13.35\%$, the four single-dominance basins still occupy $63.1\%$ of the feasible three-dimensional simplex volume (estimated by uniform sampling).

\begin{figure}[!htbp]
  \centering
  \includegraphics[width=0.345\textwidth]{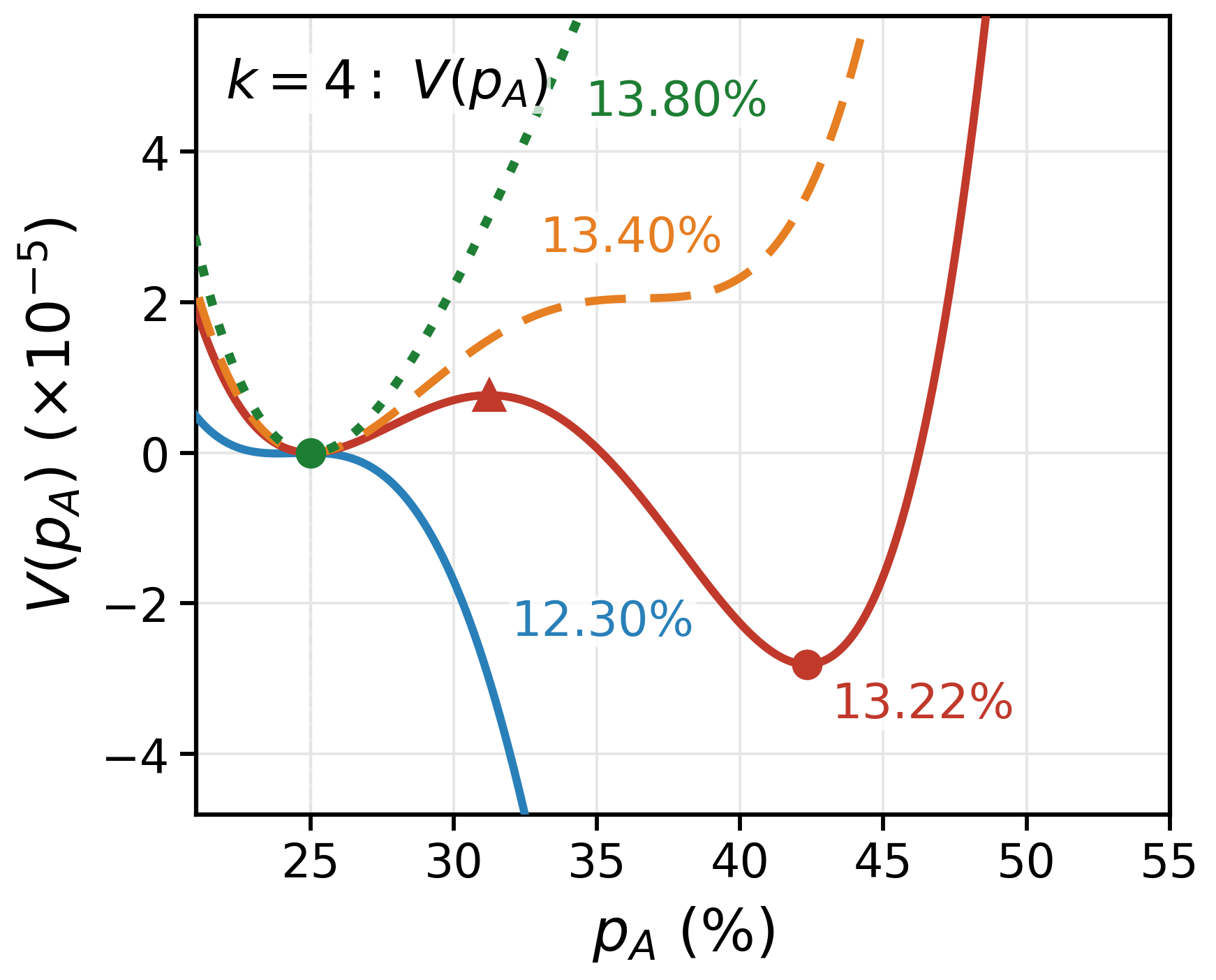}
  \caption{Effective potential $V(p_A)$ along $p_B = p_C = p_D = (1 - p_A)/3$ for $m = 4, k = 4$ at $a = 12.30\text{--}13.80\%$; dots and triangle mark the wells and barrier saddle at $a = 13.22\%$.}
  \label{fig14}
\end{figure}

Substituting $p_B = p_C = p_D = (1 - p_A)/3$ into Eq.~\eqref{eq1} yields a one-dimensional reduced map $\Delta p_A = f(p_A; a)$, from which we define the continuous-time effective potential
\begin{equation}
\label{eq25}
V(p_A; a) = -\int_{1/4}^{p_A} f(u; a)\,du ,
\end{equation}
plotted in Fig.~\ref{fig14}. Between $a = 12.50\%$ and $13.40\%$, both the four-way deadlock and the single-dominance states are locally stable in the transverse directions as well, as follows directly from Eqs.~\eqref{eq8} and \eqref{eq9} and is confirmed by Fig.~\ref{fig13}. Inside the window at $a = 13.22\%$, the deadlock well at $p_A = 25\%$ and the dominance well at $p_A \approx 42.3\%$ coexist across a barrier generated by three-way ties; at $a = 13.40\%$, the dominance well flattens into an inflection point at $p_A = 36.6\%$ and disappears.

For general full-symmetry systems ($k = m$), the deadlock threshold fixes the total inflexible share at $A_{\mathrm{lock}} \equiv m\,a_{\mathrm{lock}}(m) = 1/2$ for all $m$, whereas the cliff satisfies $A_{\mathrm{cliff}}(m) \equiv m\,a_{\mathrm{cliff}}(m) = 1 - 2/\sqrt{m} + O(m^{-1}) \to 1$. The relative hysteresis window $(1/2, A_{\mathrm{cliff}}(m))$ thus widens from a single point at $m = 2$ to the entire upper half $(1/2, 1)$ as $m \to \infty$. At the cliff, Eq.~\eqref{eq5} gives $x^\star = 1/\sqrt{m - 1}$ and the exact shares $p_{\mathrm{dom}}^\star(m) = 1/(\sqrt{m - 1} + 1)$ and $p_{\mathrm{min}}^\star(m) = 1/[\sqrt{m - 1}(\sqrt{m - 1} + 1)]$, obeying $p_{\mathrm{dom}}^\star + (m - 1)p_{\mathrm{min}}^\star = 1$; the absolute collapse jump $\Delta p(m) = p_{\mathrm{dom}}^\star(m) - 1/m$ peaks at $15.01$~pp for $m = 9$ ($26.12\% \to 11.11\%$) and decays as $1/\sqrt{m}$, while the ratio $m\,p_{\mathrm{dom}}^\star(m) \sim \sqrt{m}$ diverges. At fixed $A_{\mathrm{tot}} = ma \in (1/2, 1)$, rescaling the one-dimensional symmetric slice by $y = m p_A$ gives $f(y/m; A_{\mathrm{tot}}/m) = m^{-2}(1 - A_{\mathrm{tot}})(y - 1)\bigl(y - A_{\mathrm{tot}}/(1 - A_{\mathrm{tot}})\bigr) + O(m^{-3})$, so the barrier saddle sits at $p_{\mathrm{bar}} \sim A_{\mathrm{tot}}/[m(1 - A_{\mathrm{tot}})]$, the dominant state approaches $p_{\mathrm{dom}} \to 1 - A_{\mathrm{tot}}$, and integrating Eq.~\eqref{eq25} yields the barrier scaling
\begin{equation}
\label{eq26}
\Delta V(m; A_{\mathrm{tot}}) \sim \frac{(2A_{\mathrm{tot}} - 1)^3}{6\,m^3\,(1 - A_{\mathrm{tot}})^2} .
\end{equation}
The competition between this deadlock line $A_{\mathrm{lock}} = 1/2$ and the cartel-exclusion threshold $A_{\mathrm{cr}}(m - 1, 1)$ for $k = m - 1$ is analyzed in Appendix~\ref{appa}.

Table~\ref{tab6} reports state-retention rates for a finite population of $N = 3000$ evolved for $150$ steps, classifying a run as retaining single dominance if the leading share stays above the saddle midpoint ($\max_i p_i > 0.30$) and as deadlock otherwise. Although the effective barrier height $\Delta V \sim 10^{-5}$ is small in absolute terms, the deterministic drift $|f(p_A)|$ near the barrier is correspondingly small, so metastable escape times grow exponentially with $N$. At $a = 13.0\text{--}13.2\%$ (total $52.0\text{--}52.8\%$), runs initialized in single dominance remain dominant $100\%$ of the time, while runs initialized in four-way deadlock stay deadlocked $74\text{--}83\%$ of the time. The elevated dominance retention after $150$ steps at $a = 13.40\%$ ($91.3\%$) and $13.60\%$ ($57.3\%$) reflects critical slowing down near the saddle-node ghost; those trajectories relax to deadlock in the long-time limit, whereas states inside $(12.50\%, 13.40\%)$ remain genuinely metastable as $N$ grows.

\begin{table}[!htbp]
  \centering
  \small
  \caption{Finite-$N$ hysteresis retention rates in the fully symmetric four-opinion model ($m = 4, k = 4$; $N = 3000$, after $150$ steps, $150$ runs per condition, maximum binomial standard error $\approx 4.1$~pp; update protocol as in Table~\ref{tab3}). Entries give the fraction of runs remaining in their initial regime after $150$ steps when started from single dominance or from the uniform four-way deadlock ($p_{i,0} = 1/4$).}
  \label{tab6}
  \renewcommand{\arraystretch}{1.25}
  \setlength{\tabcolsep}{10pt}
  \begin{tabular}{ccc}
    \toprule
    $a$ (total $4a$) & Start dominant $\to$ remain dominant & Start deadlock $\to$ remain deadlock \\
    \midrule
    $12.00\%$ ($48.0\%$) & $100.0\%$ & $12.0\%$ \\
    $12.50\%$ ($50.0\%$) & $100.0\%$ & $27.3\%$ \\
    $12.80\%$ ($51.2\%$) & $100.0\%$ & $50.7\%$ \\
    $13.00\%$ ($52.0\%$) & $100.0\%$ & $74.0\%$ \\
    $13.20\%$ ($52.8\%$) & $100.0\%$ & $83.3\%$ \\
    $13.40\%$ ($53.6\%$) & $91.3\%$  & $97.3\%$ \\
    $13.60\%$ ($54.4\%$) & $57.3\%$  & $99.3\%$ \\
    \bottomrule
  \end{tabular}
\end{table}

\subsection{Symmetry breaking under \texorpdfstring{$3 + 1$}{3 + 1} and \texorpdfstring{$2 + 2$}{2 + 2} perturbations}
\label{sec6b}

\begin{figure}[!htbp]
  \centering
  \begin{minipage}[t]{0.5\textwidth}
    \centering
    \includegraphics[width=0.80\linewidth]{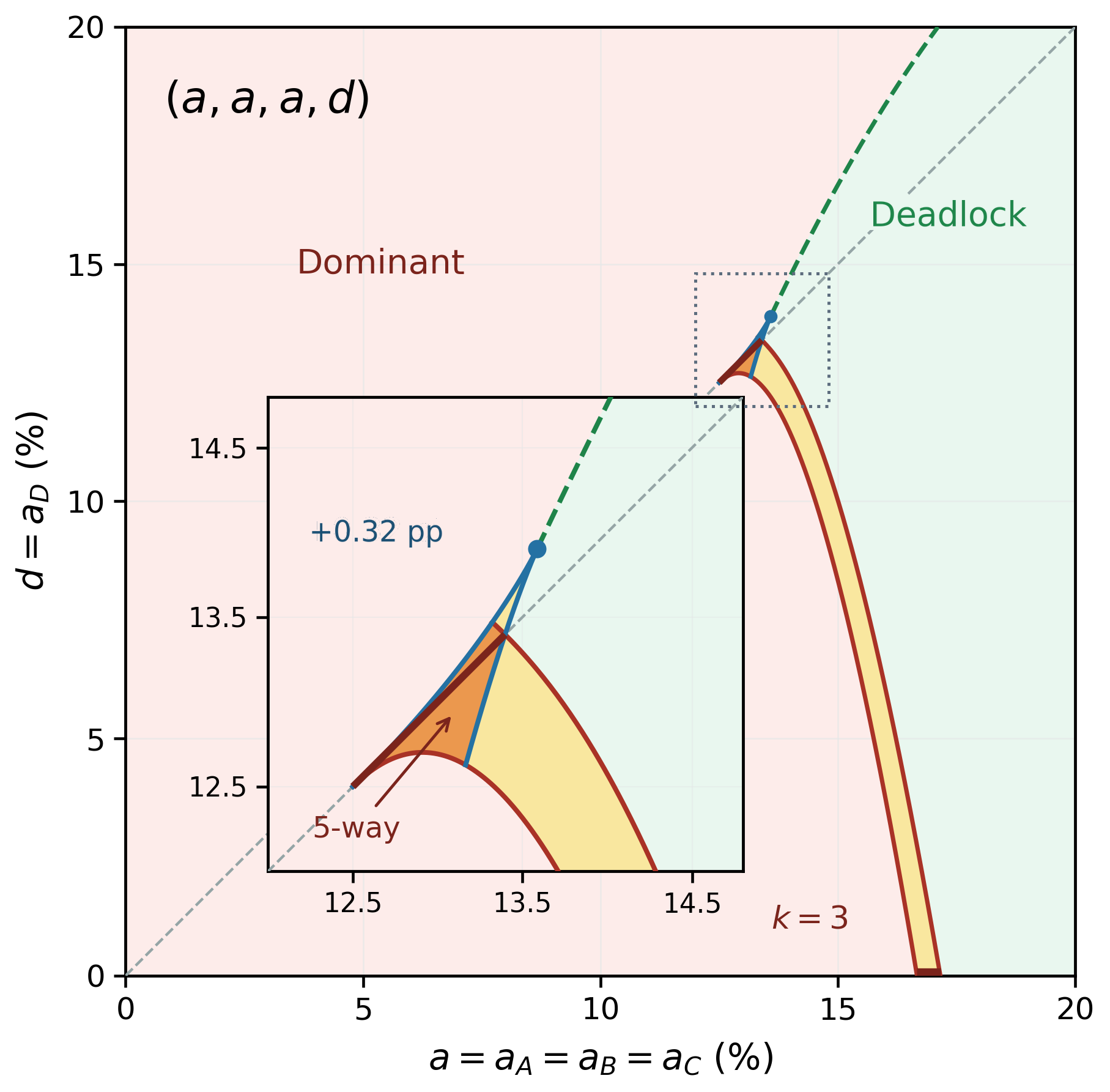}\\[2pt]
    {\small (a) $3 + 1$ type: $(a, a, a, d)$}
  \end{minipage}\hfill
  \begin{minipage}[t]{0.5\textwidth}
    \centering
    \includegraphics[width=0.80\linewidth]{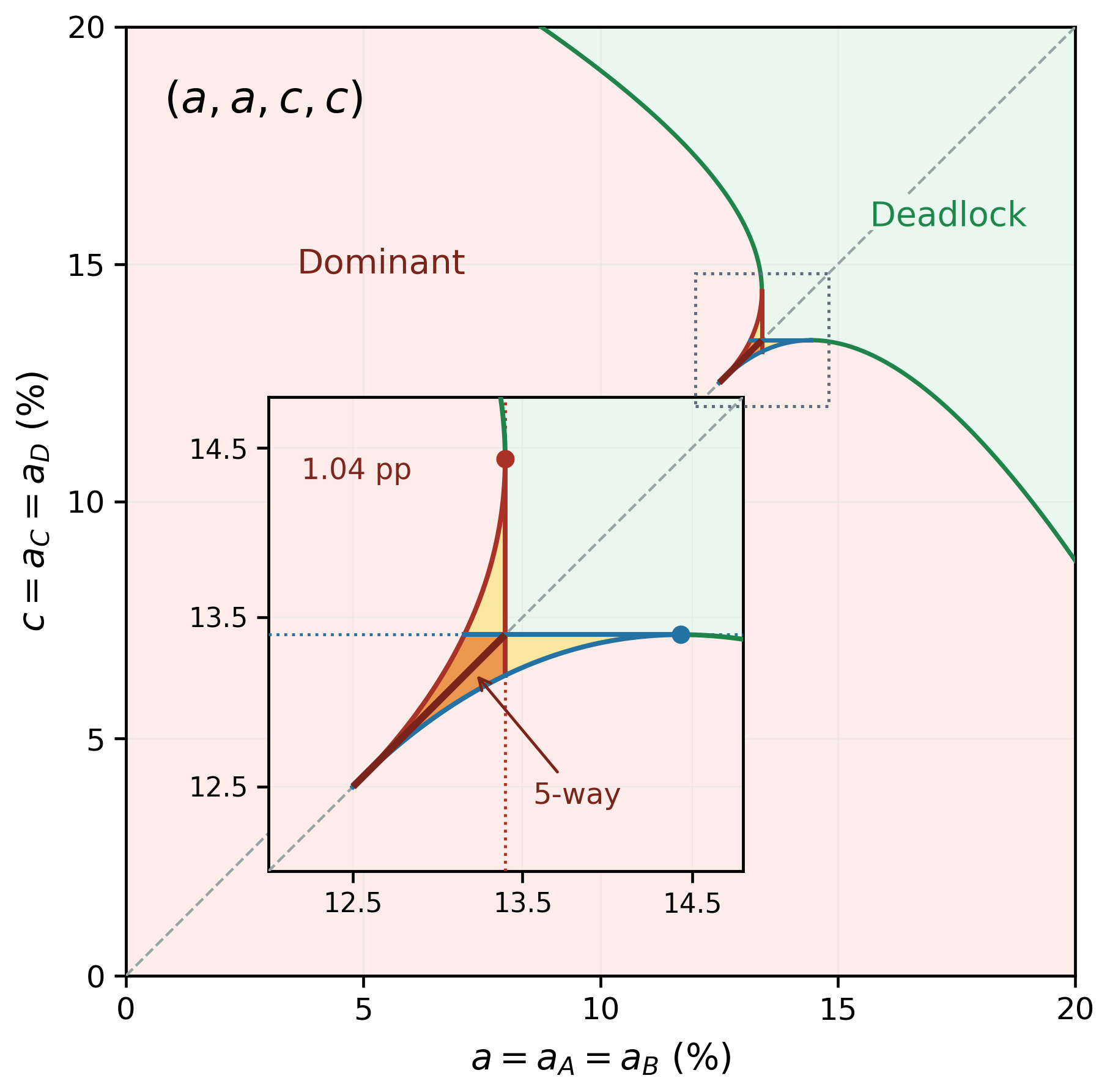}\\[2pt]
    {\small (b) $2 + 2$ type: $(a, a, c, c)$}
  \end{minipage}
  \caption{Asymmetric phase diagrams for $m = 4, k = 4$ (inset $12.0\text{--}14.8\%$; light red: dominance; light green: deadlock; orange: five-attractor hysteresis; gray dashed: symmetry axis). Yellow marks the four-attractor band in (a) (cusp at $d - a \approx +0.32$~pp) and the tristable wings in (b) (tricritical points at $|c - a| \approx 1.04$~pp).}
  \label{fig15}
\end{figure}

Figure~\ref{fig15} shows two-parameter phase diagrams over $[0\%, 20\%]^2$ for $3 + 1$ symmetry breaking $(a, a, a, d)$ and $2 + 2$ symmetry breaking $(a, a, c, c)$. In the $3 + 1$ slice (Fig.~\ref{fig15}(a)), fixed points along the symmetry line $p_A = p_B = p_C = (1 - p_D)/3$ satisfy the cubic $-4p_D^3 + (5 - 9a + d)p_D^2 - (1 + 2d)p_D + d = 0$. When one faction is slightly stronger ($d > a$), coexistence between $D$ dominance and deadlock terminates at an exact triple-root cusp at $d - a \approx +0.32$~pp ($a \approx 13.59\%$, $d \approx 13.90\%$, $p_D^\star \approx 32.64\%$, transverse eigenvalue $0.946 < 1$), roughly three times the width at $m = 3, k = 3$. Conversely, when three factions are equally stronger ($d < a$), the four-attractor band never closes: it connects smoothly from the $k = 4$ window ($12.50\text{--}13.40\%$) all the way to the $k = 3$ window ($16.67\text{--}17.16\%$) on the $d = 0$ axis. The $k = 4$ and $k = 3$ deadlock hysteresis windows thus belong to a single continuous phase band.

In the $2 + 2$ slice $(a, a, c, c)$ (Fig.~\ref{fig15}(b)), when $C$ and $D$ occupy the $p_+$ and $p_-$ branches respectively, $c$ cancels identically in $p_+(x; c) + p_-(x; c) = x$. The existence condition for $C$- (or $D$-) dominance fixed points therefore reduces to $3x^2 + (4a - 4)x + 1 = 0$, giving the exact vertical upper bound $a = 1 - \sqrt{3}/2 \approx 13.40\%$ (and symmetrically the horizontal bound $c = 13.40\%$ for $A, B$ dominance). Meanwhile, the $2 + 2$ deadlock destabilizes against $C\text{--}D$ symmetry breaking at $x = 4c$, defining the exact pitchfork curve $a = 1 - 3c - 1/(16c)$. This curve has quadratic tangency with the vertical line $a = 1 - \sqrt{3}/2$ at its maximum $c = 1/(4\sqrt{3}) \approx 14.43\%$, producing two symmetric tristable hysteresis wings that extend to the exact tricritical points $(13.40\%, 14.43\%)$ and $(14.43\%, 13.40\%)$. Their asymmetry tolerance $|c - a| = 7\sqrt{3}/12 - 1 \approx 1.04$~pp is more than three times the $3 + 1$ cusp width and twice the two-strong-factions bound of $m = 3, k = 3$. As long as the leading two or three factions match each other in committed core size, deadlock hysteresis at $m = 4$ survives structurally under asymmetric perturbations.

\FloatBarrier

\section{Discussion and conclusions}
\label{sec7}

We have derived the exact closed-form $r = 3$ Galam map for general $m$ opinions (Eq.~\eqref{eq1}) and its closed-form Jacobian stability spectrum (Eqs.~\eqref{eq6}--\eqref{eq9}), and used them to analyze the dynamics of three- and four-opinion systems organized by the number $k$ of inflexible factions. Table~\ref{tab7} collects the principal critical values across $m = 2, 3, 4$.

\begin{table}[!htbp]
  \centering
  \small
  \caption{Summary of principal critical values in the multi-opinion Galam model ($r = 3$, $m = 2, 3, 4$). All thresholds except deadlock onset follow the master formula $a_{\mathrm{cr}}(k, s)$ in Eq.~\eqref{eq5cr}.}
  \label{tab7}
  \renewcommand{\arraystretch}{1.22}
  \setlength{\tabcolsep}{4pt}
  \begin{tabularx}{\linewidth}{@{}llccc>{\raggedright\arraybackslash}X@{}}
    \toprule
    Term & Symbol & $(m, k)$ & Exact & Value & Dynamical meaning \\
    \midrule
    Democratic dictatorship & $a_{\mathrm{dict}}$ & $(2, 1)$ & $3 - 2\sqrt{2}$ & $17.16\%$ & Global minority victory ($s = 1$ boundary) \\
    \textit{Tertius gaudens} & $a_{\mathrm{tg}}$ & $(3, 1)$ & $5 - 2\sqrt{6}$ & $10.10\%$ & Victory over 2 balanced rivals (fragile at finite $N$ for $m = 3$) \\
    Unintended \textit{divide et impera} & $a_{\mathrm{div}}$ & $(4, 1)$ & $7 - 4\sqrt{3}$ & $7.18\%$ & Lower bound from 3-way split (stabilizes $10\text{--}12\%$ at finite $N$) \\
    Weak Duverger threshold & $a_{\mathrm{wD}}$ & $(4, 2)$ & $\frac{3}{2} - \sqrt{2}$ & $8.58\%$ & Joint exclusion of two split challengers \\
    Strong Duverger threshold & $a_{\mathrm{sD}}$ & $(3, 2), (4, 2)$ & $1 - \frac{\sqrt{3}}{2}$ & $13.40\%$ & Unconditional exclusion of a single challenger (\textit{tertius miserabilis}) \\
    One-third wall & $a_{\mathrm{wall}}$ & $(4, 3)$ & $1/9$ & $11.11\%$ & Rational 3-party cartel excluding a 4th floater \\
    Three-way deadlock onset & $a_{\mathrm{lock}}(3)$ & $(3, 3), (4, 3)$ & $1/6$ & $16.67\%$ & Lower bound of 3-party deadlock hysteresis \\
    Three-party dominance cliff & $a_{\mathrm{cliff}}(3)$ & $(3, 3), (4, 3)$ & $3 - 2\sqrt{2}$ & $17.16\%$ & Discontinuous collapse $41.4\% \to 33.3\%$ \\
    Four-way deadlock onset & $a_{\mathrm{lock}}(4)$ & $(4, 4)$ & $1/8$ & $12.50\%$ & Lower bound of 5-attractor deadlock hysteresis \\
    Dominance cliff & $a_{\mathrm{cliff}}(4)$ & $(4, 4)$ & $1 - \frac{\sqrt{3}}{2}$ & $13.40\%$ & Discontinuous collapse $36.6\% \to 25.0\%$ \\
    \bottomrule
  \end{tabularx}
\end{table}

Organizing the system by $k$ isolates three general mechanisms in multi-opinion majority rule. With a single inflexible faction ($k = 1$), fracturing the opposition from two camps into three lowers the first threshold, removes critical slowing down, and opens a lower buffer interval that stabilizes minority breakthroughs in the $10\text{--}12\%$ band against finite-$N$ noise. At $k = 2$ and $k = 3$, the local majority-rule update itself produces implicit cartel closure: $k$ established inflexible factions unconditionally eliminate a $(k + 1)$th floating challenger above $a_{\mathrm{cr}}(k, 1) = (\sqrt{k + 1} + 1)^{-2}$. As Figs.~\ref{fig6} and \ref{fig10} show, the strong and weak Duverger thresholds and the one-third wall lie on unified phase boundaries connected by continuous deformation of the inflexible allocation. Because the combined inflexible share needed to sustain a cartel, $k\,a_{\mathrm{cr}}(k, 1)$, grows monotonically with $k$ ($17.2\%, 26.8\%, 33.3\%, 38.2\%$ for $k = 1, 2, 3, 4$), a two-party system ($k = 2$) emerges as the lowest-cost competitive cartel whenever the total pool of committed voters is bounded, even before institutional electoral rules come into play. Once $k \ge 3$, the friction barrier of three-way ties converts continuous deadlock into first-order deadlock hysteresis; the $k = 3$ and $k = 4$ windows join into a single continuous phase band that survives asymmetric perturbations at $m = 4$.

Our analysis assumes well-mixed (mean-field) interactions and a status-quo rule for three-way ties in triads ($r = 3$). Asynchronous single-triad updates share the same $N \to \infty$ map up to time rescaling and exhibit comparable $O(N^{-1/2})$ finite-$N$ fluctuations. Because deadlock hysteresis arises directly from the friction of three-way ties, alternative tie-breaking rules merit systematic study. If, for instance, floaters in a triad $(A, b, c)$ containing one inflexible adopt each of the three opinions with equal probability, the expected post-update share of opinion $A$ rises from $1/3$ to $5/9$ (while $B$ and $C$ drop to $2/9$), breaking the floater--inflexible symmetry inside ties even in the $N \to \infty$ limit. How such tie rules, as well as local interactions on spatial, hypergraph, or community-structured networks~\cite{noonan2021,iacopini2022}, alter the critical values and barrier heights remains open, along with the codimension-2 bifurcation classification of the asymmetric three-inflexible space $(a, b, c)$ and the oscillatory or chaotic dynamics induced by contrarian agents~\cite{galam2012}.

For $m = 2$, the minimal local majority-rule model proposed by Serge Galam in 1986 appears as a simple one-dimensional map describing democratic dictatorship ($17.2\%$) and continuous deadlock ($25\%$). Raising the number of opinions without adding any complexity to the update rule produces \textit{tertius gaudens} and implicit exclusion at $m = 3$, and finite-$N$ stabilization in the $10\%$ band, the exact rational $1/9$ one-third wall, and tie-driven first-order deadlock hysteresis at $m = 4$. Four decades on, a rule compact enough to fit on a single line continues to yield new collective phenomena.

\section*{Acknowledgments}

This work was supported by JSPS KAKENHI Grant No.\ JP25K07170 (Grant-in-Aid for Scientific Research (C), ``Mathematics of Majority Rule with Active Agents'').

\FloatBarrier

\newpage

\appendix
\section{Physical classification of critical values and general-\texorpdfstring{$m$}{m} attractor menus}
\label{appa}

\subsection{Crowding constraint and stability of pure-floater factions}
\label{appa1}

The final states of the $r = 3$ majority-rule map obey a simple crowding constraint: at any linearly stable fixed point, at most one opinion can hold a share strictly larger than $x/2$. If two opinions both exceed $x/2$, triad majority updates amplify any slight imbalance between them and drive the pair apart. Formally, in the characteristic equation~\eqref{eq7}, $\mu_i > 1$ holds if and only if $p_i > x/2$. Because all weights $2(p_i - a_i)p_i$ are nonnegative and the unphysical root $\lambda_0 = 1 - S_2$ satisfies $\lambda_0 \le 1$, interlacing of a diagonal matrix perturbed by a negative rank-1 matrix implies that two or more entries with $\mu_i > 1$ necessarily leave at least one physical eigenvalue at $\lambda > 1$ (either between two distinct $\mu_i$ values or at a degenerate $\mu_i > 1$).

A surviving pure-floater faction ($a_i = 0$) sits at $p_{\mathrm{fl}} = x > x/2$ and therefore claims that sole dominant slot. Even under arbitrary asymmetric allocations $(a_1, \dots, a_m)$, a pure-floater faction can remain linearly stable only when all other pure-floater factions are extinct ($s = 1$) and every inflexible faction is pushed onto the lower branch $p_-(x; a_i) < x/2$. Each inflexible faction on $p_-$ still carries a strictly positive cushion of floaters, $p_- - a_i = p_-^2/x > 0$, because minority pairs occasionally recruit floaters from other camps. At the collapse point $a_{\mathrm{cr}}(k, 1)$ in the symmetric case, the ratio $p_-^\star/a_{\mathrm{cr}}(k, 1) = 1 + 1/\sqrt{k + 1}$ equals $1.71$ ($m = 2$), $1.58$ ($m = 3$), and $1.50$ ($m = 4$), and approaches $1$ only as $k \to \infty$ (or for $a \ll a_{\mathrm{cr}}(k, 1)$).

\subsection{Three attractor classes and two classes of critical values}
\label{appa2}

In the symmetric system ($k$ factions with equal inflexible share $a$ and $m - k$ pure-floater factions), this crowding constraint leaves only three classes of stable attractors:
\begin{itemize}
  \setlength{\itemsep}{2pt}
  \setlength{\parskip}{0pt}
  \item \textbf{Single-dominance states} ($k$ states, $s = 0$): dominance led by one of the $k$ inflexible factions.
  \item \textbf{Minority deadlock} ($1$ state, $s = 1,\; k_+ = 0,\; k_- = k$): all $k$ inflexible factions are tied equally on the lower branch $p_-$ while one pure-floater faction wins.
  \item \textbf{Floater-extinct deadlock} ($1$ state, $s = 0,\; p_i = 1/k$, requiring $k \ge 2$): all pure-floater factions are eliminated and the $k$ inflexible factions are deadlocked equally.
\end{itemize}

Accordingly, the critical values split into two physical classes:
\begin{itemize}
  \setlength{\itemsep}{2pt}
  \setlength{\parskip}{0pt}
  \item \textbf{Menu-changing thresholds} create or destroy a stable attractor and thereby alter the set of possible final states: $a_{\mathrm{cr}}(k, 1)$ (destroying minority deadlock for $k < m$), $a_{\mathrm{lock}}(k) = 1/(2k)$ (stabilizing floater-extinct deadlock at $A_{\mathrm{tot}} = 1/2$ for $k \ge 2$), and $a_{\mathrm{cliff}}(m) = a_{\mathrm{cr}}(m - 2, 1)$ (destroying single-faction dominance for $k = m \ge 3$).
  \item \textbf{Channel-opening thresholds} leave the attractor menu intact while reorganizing unstable fixed points and separatrix geometry, controlling which initial conditions drain to which outcome under finite-$N$ noise: all $s \ge 2$ saddle-node thresholds $a_{\mathrm{cr}}(k, s)$ (such as $a_{\mathrm{tg}}$, $a_{\mathrm{div}}$, and $a_{\mathrm{wD}}$) together with pitchfork bifurcations (such as $a_{\mathrm{pf}} = 1/8$ at $m = 3, k = 2$ and $a = 1/12$ at $m = 4, k = 2$).
\end{itemize}

\subsection{Threshold reversal at \texorpdfstring{$m = 9 \to 10$}{m = 9 -> 10} and large-\texorpdfstring{$m$}{m} attractor menus}
\label{appa3}

Comparing the two deadlock thresholds for a $k = m - 1$ inflexible cartel facing a single floating challenger ($s = 1$) reveals a reversal in order between $m = 9$ and $m = 10$. The floater-extinct deadlock always stabilizes at total inflexible share $A_{\mathrm{lock}} = 1/2$, independent of $k$. By contrast, the total inflexible share at $a_{\mathrm{cr}}(k, s)$ depends only on the fraction $f = k/(s + k)$ of surviving factions carrying inflexibles:
\begin{equation}
\label{eq27}
A_{\mathrm{cr}}(k, s) \equiv k\,a_{\mathrm{cr}}(k, s) = \frac{1 - \sqrt{1 - f}}{1 + \sqrt{1 - f}} .
\end{equation}
Setting $A_{\mathrm{cr}}(k, s) = 1/2$ gives $f = 8/9$, or $k = 8s$. For $s = 1$, the two thresholds coincide exactly at $k = 8$ ($m = 9$, $a = 1/16$). For all $m \le 9$, the cartel eliminates the floating challenger before floater-extinct deadlock can stabilize; for all $m \ge 10$ ($k \ge 9$), the order reverses, and the floater-extinct deadlock on the transversely attracting boundary $p_m = 0$ ($\lambda = 1 - S_2 < 1$) stabilizes before the cartel can eliminate the lone floating challenger. Table~\ref{tab8} lists the resulting attractor menus as $a$ increases.

At $m = 10$ ($k = 9$), the $(k + 2)$-attractor coexistence window spans $50.0\% < A_{\mathrm{tot}} < 51.95\%$; since $A_{\mathrm{cr}}(k, 1) = 1 - 2/\sqrt{k} + O(k^{-1}) \to 1$, it widens to the entire upper half $(1/2, 1)$ as $m \to \infty$. On the interior branch where all pure-floater factions survive ($s = m - k$), the per-faction threshold $a_{\mathrm{cr}}(k, m - k) = (\sqrt{m} + \sqrt{m - k})^{-2}$ increases monotonically with $k$ inside the asymptotic factor-of-4 band $[1/(4m),\, 1/m]$. In total inflexible share $A_{\mathrm{cr}}$, however, the ratio between a fragmented cartel confronting one floating opinion ($k = m - 1, s = 1$, $A_{\mathrm{cr}} \to 1$) and a single inflexible faction confronting a fragmented opposition ($k = 1, s = m - 1$, $A_{\mathrm{cr}} \sim 1/(4m)$) diverges as $4m$.

\begin{table}[!htbp]
  \centering
  \small
  \caption{General-$m$ attractor menus as $a$ increases across the menu-changing thresholds for $k = m \ge 3$ and $k = m - 1$ (with $A_{\mathrm{lock}} = 1/2$ and $A_{\mathrm{cr}}(k, 1) = (\sqrt{k + 1} - 1)/(\sqrt{k + 1} + 1)$). At $m = 9$ ($k = 8$), $a_{\mathrm{cr}}(8, 1) = a_{\mathrm{lock}}(8) = 1/16$ coincide.}
  \label{tab8}
  \renewcommand{\arraystretch}{1.22}
  \setlength{\tabcolsep}{3.5pt}
  \begin{tabularx}{\linewidth}{@{}ll>{\raggedright\arraybackslash}Xc@{}}
    \toprule
    Regime & Interval of $a$ & Stable attractors (menu) & Count \\
    \midrule
    $k = m \ge 3$ & $a < a_{\mathrm{lock}}(m)$ & $m$ inflexible single-dom. & $m$ \\
     & $a_{\mathrm{lock}}(m) < a < a_{\mathrm{cliff}}(m)$ & $m$ inflexible single-dom. + floater-extinct deadlock & $m + 1$ \\
     & $a > a_{\mathrm{cliff}}(m)$ & floater-extinct deadlock & $1$ \\
    \midrule
    $k = m - 1,\; m \le 9$ & $a < a_{\mathrm{cr}}(k, 1)$ & $k$ inflexible single-dom. + minority deadlock & $k + 1$ \\
     & $a_{\mathrm{cr}}(k, 1) < a < a_{\mathrm{lock}}(k)$ & $k$ inflexible single-dom. & $k$ \\
     & $a_{\mathrm{lock}}(k) < a < a_{\mathrm{cliff}}(k)$ & $k$ inflexible single-dom. + floater-extinct deadlock & $k + 1$ \\
     & $a > a_{\mathrm{cliff}}(k)$ & floater-extinct deadlock & $1$ \\
    \midrule
    $k = m - 1,\; m \ge 10$ & $a < a_{\mathrm{lock}}(k)$ & $k$ inflexible single-dom. + minority deadlock & $k + 1$ \\
     & $a_{\mathrm{lock}}(k) < a < a_{\mathrm{cr}}(k, 1)$ & $k$ inflexible single-dom. + minority deadlock + floater-extinct deadlock & $k + 2$ \\
     & $a_{\mathrm{cr}}(k, 1) < a < a_{\mathrm{cliff}}(k)$ & $k$ inflexible single-dom. + floater-extinct deadlock & $k + 1$ \\
     & $a > a_{\mathrm{cliff}}(k)$ & floater-extinct deadlock & $1$ \\
    \bottomrule
  \end{tabularx}
\end{table}

\end{document}